\ifdefined\pdftexversion\pdfoutput=1\relax\fi % arXiv (pdfLaTeX): PDF output; skipped under XeTeX/tectonic
\documentclass[10pt,twocolumn,letterpaper]{article}

\usepackage[pagenumbers]{cvpr}   % arXiv version: final layout with page numbers

\usepackage[utf8]{inputenc}
\usepackage[T1]{fontenc}
\usepackage{amsfonts}
\usepackage{amsthm}       % proof environment (appendix)
\usepackage{nicefrac}
\usepackage{multirow}
\usepackage[expansion=false]{microtype} % XeTeX (tectonic) has no font expansion; keep pdfLaTeX (arXiv) line breaks the same
\usepackage{tikz}        % Fig. 2 and the latency plot are TikZ (figures/*.tex)
\usetikzlibrary{arrows.meta,calc,positioning,fit,backgrounds}

\definecolor{cvprblue}{rgb}{0.21,0.49,0.74}
\usepackage[pagebackref,breaklinks,colorlinks,allcolors=cvprblue]{hyperref}
\hypersetup{pdftitle={AtomTrick: Equivariant Force Fields via Learned O(2)-Linear Projections}, pdfauthor={Runwei Lu, Shenji Wan}}

\def\paperID{*****}
\def\confName{CVPR}
\def\confYear{2027}

\title{\textsc{AtomTrick}: Equivariant Force Fields via Learned $\boldsymbol{\mathrm{O}(2)}$-Linear Projections}

\author{Runwei Lu \qquad Shenji Wan\\
New York University Shanghai\\
{\tt\small \{rl4689, sw5973\}@nyu.edu}
}

\begin{document}
\maketitle

\begin{abstract}
  %===========================================================================
  % Abstract
  %===========================================================================
Equivariant machine learning force fields represent each atom by spherical tensor features, and their central design question is how one atom's features should influence another's. The standard Clebsch--Gordan (CG) tensor product couples tensors that share an origin, whereas an interatomic message combines features expanded about different atoms, so the product guarantees equivariance but gives the message no physical meaning. We instead read a hidden state, as in SOAP and ACE, as the expansion of a function describing the atom's environment. An interatomic interaction then has two parts: a change of origin that re-expresses the sender's function about the receiver, and a map that extracts the sender's influence from it. The change of origin is an $\mathrm{O}(2)$-equivariant linear map about the bond axis, and the second part must share this symmetry, which is stricter than the edge-aligned $\mathrm{SO}(2)$ layers of existing models. Building on this symmetry, we design \textup{\textsc{AtomTrick}}, a CG-free equivariant transformer whose keys and values are learned, radially gated $\mathrm{O}(2)$-linear projections in the bond frame, with provable $\mathrm{O}(3)$ equivariance. \textup{\textsc{AtomTrick}} matches or improves on strong equivariant baselines on rMD17, MD22 and SPICE, is faster than the equivariant transformers it is compared with in nearly every setting, and runs stable nanosecond molecular dynamics.
\end{abstract}

%===========================================================================
% Introduction
%===========================================================================
% Fig. 1 is defined before the section heading so that it floats to the top of p.~2.
\begin{figure*}[t]
  \centering
  \includegraphics[width=\textwidth]{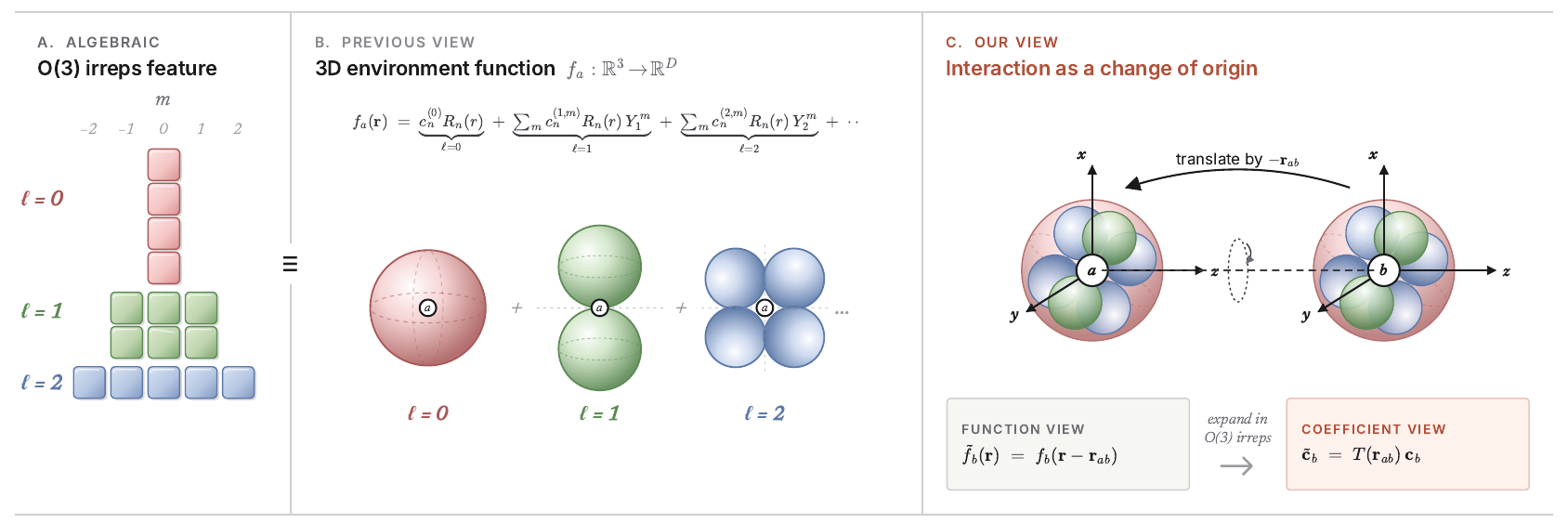}
  \caption{\textbf{(A)}~Algebraic (irrep) view of the per-atom hidden state
  (schematic, $\ell\le 2$; the number of rows per degree is illustrative, and \textsc{AtomTrick} uses the same $C$ channels for every degree). \textbf{(B)}~Previous view: the equivalent density
  view underlying SOAP and ACE, in which the irrep features are
  expansion coefficients of an environment function
  $f_a\colon\mathbb{R}^3\to\mathbb{R}^K$ (written $\mathbb{R}^D$ in the panel). \textbf{(C)}~Our view: re-expressing $f_b$ about
  atom $a$ (a change of origin) acts on the coefficients as a linear map
  $\mathbf{T}(\mathbf{r}_{ab})$ that is $\mathrm{O}(2)$-equivariant around the
  bond axis and, in a bond-aligned frame, block-diagonal in $|m|$. This fixes the symmetry class and
  block structure of the learned edge operator (Eq.~\eqref{eq:per_m}), which
  is not trained to approximate $\mathbf{T}$. Panel~(C) labels the receiver
  $a$ and the sender $b$, so $\mathbf{r}_{ab}=\mathbf{x}_b-\mathbf{x}_a=-\mathbf{r}_{ij}$
  and the operator the panel labels $\mathbf{T}(\mathbf{r}_{ab})$ is the one
  written $\mathbf{T}(\mathbf{r}_{ij})$ in Eq.~\eqref{eq:translation_linear}; the arrow moves the expansion origin from $b$ to $a$.}
  \label{fig:overview}
\end{figure*}

\section{Introduction}
\label{sec:intro}

Machine learning force fields (MLFFs) bring near \textit{ab initio} accuracy
to molecular simulation at a small fraction of the cost of quantum-mechanical
calculations~\citep{unke2021machine}. Because energies are invariant and forces
equivariant under rotations and reflections, many of the most accurate MLFFs
represent each atom by spherical tensor features that transform predictably
under a change of
frame~\citep{thomas2018tensor,batzner20223,batatia2022mace}. The central
design question for such models is how the features of one atom should
influence those of another.

The standard answer is the Clebsch--Gordan (CG) tensor product, the primitive
at the heart of NequIP~\citep{batzner20223} and MACE~\citep{batatia2022mace}.
The CG product is the natural way to couple two spherical tensors that share an
origin. An interatomic message, however, is not such a coupling. It takes the
features of atom $j$, combines them with the spherical harmonics of the bond
direction, and delivers the result to atom $i$. Used in this way, the product
is a generic bilinear rule: it guarantees that the message transforms
correctly, but it says little about what the message means. It also ignores a
basic fact of the geometry, namely that the two atoms expand their features
about different origins. The features are combined as if they shared one, so the
change of origin that relates the two bases, and the constraint it places on a
message, is never taken into account. CG-free
models such as GotenNet~\citep{aykent2025gotennet} reach competitive accuracy
with scalar gating and tensor attention, which shows that the product itself is
not essential; what the message means, and the change of origin behind it,
remain unaddressed. What an interatomic message should look like has
remained an open question.

This paper answers that question by returning to the atom-centred environment
view of SOAP~\citep{bartok2013representing} and ACE~\citep{drautz2019atomic}.
An atom's hidden state can be read as the spherical-harmonic coefficients of a
function that describes its local environment. A message from atom $j$ to atom
$i$ then has a clear structure with two parts: a change of origin along the
bond vector, which re-expresses $j$'s environment about $i$
(Fig.~\ref{fig:overview}), followed by a map that extracts from the
re-expressed environment how $j$ influences $i$. The change of origin
makes the mismatch of origins explicit and, more importantly, determines the
symmetry both parts of the message must have. Once the bond vector is held
fixed, the only remaining symmetries are rotations about it and reflections
through planes that contain it, which together form the group $\mathrm{O}(2)$.
In a frame aligned with the bond, an $\mathrm{O}(2)$-equivariant operator keeps
components of equal $|m|$ together and treats $+m$ and $-m$ alike. Rather than
implementing the change of origin itself, we take its symmetry as the design
principle for the whole interaction (Sec.~\ref{sec:theory}).

Building on this principle, we introduce \textsc{AtomTrick}, a CG-free
equivariant transformer whose keys and values are learned
$\mathrm{O}(2)$-equivariant linear maps, applied in the bond frame and
modulated by the interatomic distance (Sec.~\ref{sec:method}). We prove that
the resulting network is equivariant under the full group $\mathrm{O}(3)$
although it never evaluates a CG coefficient. Experiments show that
\textsc{AtomTrick} improves on strong equivariant baselines on rMD17 and
SPICE and is competitive in force accuracy on MD22; on rMD17, the full
$\mathrm{O}(2)$ operator is more accurate than an otherwise identical
$\mathrm{SO}(2)$ variant on every molecule, which isolates the benefit of the
reflection constraint (Sec.~\ref{sec:experiments}). With every model
compiled, \textsc{AtomTrick} is faster than Equiformer and EquiformerV2 in
every setting and than GotenNet in most, second only to MACE, and it runs
stable nanosecond molecular dynamics simulations.
%===========================================================================
% Related work
%===========================================================================
\section{Related work}
\label{sec:related}

\paragraph{Invariant molecular representations.}
Early neural network potentials such as SchNet~\citep{schutt2017schnet} operate on invariant features with continuous-filter convolutions on distances; DimeNet~\citep{gasteiger2020directional} and DimeNet++~\citep{gasteiger2020fast} add bond angles through directional message passing, and GemNet~\citep{gasteiger2021gemnet} further adds dihedral angles. Invariant bottlenecks limit how directional information propagates across layers~\citep{joshi2023expressive}.

\paragraph{Equivariant architectures with tensor products.}
Tensor Field Networks~\citep{thomas2018tensor} introduced rotation-equivariant networks built from $\mathrm{SO}(3)$ irreps and CG tensor products. This framework underlies NequIP~\citep{batzner20223}, which labels irreps by parity to obtain $\mathrm{O}(3)$ equivariance and couples node irreps with edge spherical harmonics, Allegro~\citep{musaelian2023learning}, which builds strictly local edge features with tensor products, and MACE~\citep{batatia2022mace}, which forms higher-body features through symmetrised CG products. SE(3)-Transformer~\citep{fuchs2020se} and Equiformer~\citep{liao2022equiformer} combine CG-based equivariance with attention, and TorchMD-Net~\citep{tholke2022equivariant} is an equivariant transformer on scalar and vector features. \textsc{AtomTrick} follows the equivariant-transformer line but forms keys and values with a learned $\mathrm{O}(2)$-equivariant linear projection instead of CG products.

\paragraph{Reducing or avoiding CG tensor products.}
EGNN~\citep{satorras2021n} uses scalar features with equivariant coordinate updates, PaiNN~\citep{schutt2021equivariant} restricts features to scalars and vectors, ViSNet~\citep{wang2024enhancing} couples scalar and vector features through vector--scalar interactive message passing, and TensorNet~\citep{simeon2023tensornet} replaces spherical irreps with Cartesian rank-2 tensors. eSCN~\citep{passaro2023reducing} rewrites an $\mathrm{SO}(3)$ convolution as an equivalent $\mathrm{SO}(2)$ convolution in an edge-aligned frame, reducing its cost to $\mathcal{O}(L^3)$, and EquiformerV2~\citep{liao2023equiformerv2} adopts these $\mathrm{SO}(2)$ linear layers. Gaunt tensor products~\citep{luo2024gaunt} tie the coupling weights to Gaunt coefficients and evaluate the product in a 2D Fourier basis, reducing the cost of a full tensor product of irreps from $\mathcal{O}(L^6)$ to $\mathcal{O}(L^3)$. QHNetV2~\citep{yu2025qhnetv2} performs off-diagonal updates and message passing in local $\mathrm{SO}(2)$ frames and fuses node features with continuous $\mathrm{SO}(2)$ tensor products. HEGNN~\citep{cen2024high} and GotenNet~\citep{aykent2025gotennet} avoid CG products through scalarisation, gating and tensor attention. \textsc{AtomTrick} shares the rotate--project--rotate-back structure of eSCN but requires the learned edge operator to commute with the full $\mathrm{O}(2)$ stabiliser of the bond axis, not just its $\mathrm{SO}(2)$ subgroup (Sec.~\ref{sec:o2linear}). Within the $\mathrm{O}(3)$-equivariant class, it differs from NequIP- and MACE-style interactions in parametrisation and cost rather than in symmetry: for a fixed edge, its per-$|m|$ blocks span exactly the parity-respecting CG paths $(\ell', \ell_f) \to \ell$ with $\ell_f \leq 2L$, while the antisymmetric $\pm m$ coupling of $\mathrm{SO}(2)$ layers corresponds to the parity-violating paths (App.~\ref{app:equivariance}); \textsc{AtomTrick} mixes these paths densely across channels and degrees with distance-independent weights and a per-$(\ell, c)$ radial gate, and never evaluates a CG coefficient.
%===========================================================================
% Theory
%===========================================================================
\section{Hidden states as environment functions}
\label{sec:theory}

We read each atom's hidden state as a function encoding its local environment (Sec.~\ref{sec:reinterpretation}) and show that re-expressing it about another atom, the first part of an interatomic interaction, is an $\mathrm{O}(2)$-equivariant linear map about the bond axis. The second part, which extracts the sender's influence from the re-expressed function, must share this symmetry, which motivates a learned $\mathrm{O}(2)$-equivariant layer in place of the CG tensor product (Sec.~\ref{sec:translation}).

\subsection{Atomic environment functions}
\label{sec:reinterpretation}

In the atom-centred density picture of SOAP \citep{bartok2013representing} and ACE \citep{drautz2019atomic}, each atom $i$ carries a density $n_i(\mathbf{r})$ on $\mathbb{R}^3$, expanded in a separable radial $\times$ spherical-harmonic basis; the coefficients are the first-layer $A$-features of MACE \citep{batatia2022mace} and share the irrep structure of the per-atom features of other equivariant MPNNs. We generalise this: the hidden state of atom $i$ is a function $f_i\colon \mathbb{R}^3 \to \mathbb{R}^K$ centred at atom $i$, with $K$ a feature dimension.

The map from a conformation to $f_i$ must be \emph{translation invariant}, since shifting the molecule does not change any atom's local environment, and \emph{rotation equivariant}: transforming the molecule by $g \in \mathrm{O}(3)$ transforms each environment function accordingly,
\begin{equation}
  \label{eq:equivariance}
  f_i(\mathbf{r}) \mapsto f_i(g^{-1}\mathbf{r}).
\end{equation}
The first holds because $f_i$ is centred at atom $i$; the second suggests expanding the angular dependence in spherical harmonics $Y_\ell^m(\hat{\mathbf{r}})$, which transform via Wigner-$D$ matrices, with any radial functions $\{R_n(r)\}_{n=1}^{N}$:
\begin{equation}
  \label{eq:env_function}
  f_i(\mathbf{r}) = \sum_{\ell=0}^{L} \sum_{m=-\ell}^{\ell} \sum_{n=1}^{N} \mathbf{c}_{i,n}^{(\ell,m)} \, R_n(\|\mathbf{r}\|) \, Y_\ell^m(\hat{\mathbf{r}}),
\end{equation}
where $\mathbf{c}_{i,n}^{(\ell,m)} \in \mathbb{R}^K$. Under $g \in \mathrm{O}(3)$, Eq.~\eqref{eq:equivariance} implies $\mathbf{c}_{i,n}^{(\ell,m)} \mapsto \sum_{m'} \rho_\ell(g)_{mm'}\,\mathbf{c}_{i,n}^{(\ell,m')}$, where $\rho_\ell(g)$ is the $\mathrm{O}(3)$ irrep on degree-$\ell$ coefficients: the Wigner-$D$ matrix for proper rotations, with parity $(-1)^\ell$ for improper elements (App.~\ref{app:equivariance}, Eq.~\eqref{eq:o3rep}). Collecting the coefficients gives a hidden state of irreps up to degree $L$,
\begin{equation}
  \label{eq:hidden_state}
  \mathbf{h}_i = \bigoplus_{\ell=0}^{L} \bigoplus_{m=-\ell}^{\ell} \mathbf{h}_i^{(\ell,m)},
\end{equation}
with $\mathbf{h}_i^{(\ell,m)} = (\mathbf{c}_{i,n}^{(\ell,m)})_{n=1}^{N} \in \mathbb{R}^{C}$ and $C = K \cdot N$. This recovers the standard equivariant representation and shifts the question from \emph{how do we couple irreps?}\ to \emph{which operations on environment functions are physically meaningful?}

\paragraph{The missing operation.} On $S^2$, the natural way to combine two functions is pointwise multiplication, which yields the parity-even CG tensor-product paths weighted by Gaunt coefficients \citep{luo2024gaunt}. The density picture on $\mathbb{R}^3$ adds a different operation, \emph{origin translation}: re-expressing one atom's environment function about another atom via the solid-harmonic addition theorem \citep{steinborn1973rotation}.

\subsection{\texorpdfstring{Interatomic interaction as $\boldsymbol{\mathrm{O}(2)}$-equivariant linear projection}{Interatomic interaction as O(2)-equivariant linear projection}}
\label{sec:translation}

Throughout, an edge $(i,j)$ carries a message from sender $j$ to receiver $i$, with $\mathbf{r}_{ij} = \mathbf{x}_i - \mathbf{x}_j$, $d_{ij} = \|\mathbf{r}_{ij}\|$ and $\hat{\mathbf{r}}_{ij} = \mathbf{r}_{ij}/d_{ij}$ (Fig.~\ref{fig:overview} uses the opposite orientation; see its caption). The first step in modelling how atom $j$'s environment influences atom $i$ is to move the origin of $f_j$ from $\mathbf{x}_j$ to $\mathbf{x}_i$: a point at $\mathbf{r}$ relative to $i$ lies at $\mathbf{r} + \mathbf{r}_{ij}$ relative to $j$, so about $i$ the function reads (Fig.~\ref{fig:overview}C)
\begin{equation}
  \label{eq:translated}
  \tilde{f}_j(\mathbf{r}) = f_j(\mathbf{r} + \mathbf{r}_{ij}).
\end{equation}
Expanding $\tilde{f}_j$ in the basis centred at $i$ gives coefficients $\tilde{\mathbf{c}}_j$ with two properties \citep{steinborn1973rotation}.

\paragraph{Linearity.} On the complete expansion $\tilde{\mathbf{c}}_j$ is linear in $\mathbf{c}_j$; truncating at degree $L$ and $N$ radial functions and projecting back onto the truncated basis gives
\begin{equation}
  \label{eq:translation_linear}
  \tilde{\mathbf{c}}_j = \mathbf{T}_{L,N}(\mathbf{r}_{ij}) \cdot \mathbf{c}_j,
\end{equation}
where $\mathbf{T}_{L,N}(\mathbf{r}_{ij})$ (``translate, then project'') has entries involving solid harmonics of $\mathbf{r}_{ij}$ and is exact up to truncation error; the projection preserves the $\mathrm{O}(2)$ structure below exactly (App.~\ref{app:equivariance}).

\paragraph{\boldmath$\mathrm{O}(2)$ symmetry.} A translation by $\mathbf{r}_{ij}$ commutes exactly with the orthogonal maps that fix the vector $\mathbf{r}_{ij}$: rotations around $\hat{\mathbf{r}}_{ij}$ and reflections through planes containing it, but not maps that reverse the axis, \eg, the inversion. These form the stabiliser $\mathrm{Stab}(\hat{\mathbf{r}}_{ij}) \cong \mathrm{O}(2)$, strictly larger than $\mathrm{SO}(2)$, so $\mathbf{T}$ is $\mathrm{O}(2)$-equivariant around $\hat{\mathbf{r}}_{ij}$.

\paragraph{From translation to a learned operator.} The exact $\mathbf{T}(\mathbf{r}_{ij})$, whose entries depend on the radial basis (App.~\ref{app:equivariance}), serves as a guide rather than as a computed quantity or a training target. An interatomic interaction composes (a)~the change of origin into the receiver's frame with (b)~a task-dependent map that extracts $j$'s influence on $i$ from its re-expressed environment. The pair geometry $(\mathbf{x}_i, \mathbf{x}_j)$ is invariant under exactly $\mathrm{Stab}(\hat{\mathbf{r}}_{ij})$, so (b) must be $\mathrm{O}(2)$-equivariant around the same axis, and so is the composition. Translation thus fixes the symmetry class and block structure of the operator; within that class we learn a shared linear map and add distance dependence through radial gates.

\paragraph{\boldmath Constructing the $\mathrm{O}(2)$-equivariant linear map.}
\label{sec:o2linear}
Because the axis varies across edges, we rotate the hidden state into a frame with $\hat{\mathbf{r}}_{ij}$ as the $z$-axis, apply a $z$-axis $\mathrm{O}(2)$-equivariant linear map, and rotate back. Let $A_{\hat{\mathbf{r}}_{ij}} \in \mathrm{O}(3)$ be any aligner with $A_{\hat{\mathbf{r}}_{ij}}\,\hat{\mathbf{r}}_{ij} = \hat{\mathbf{z}}$ (a proper rotation in the implementation, Sec.~\ref{sec:network}; any $\mathrm{O}(3)$ element in the analysis, App.~\ref{app:well_defined}).

\emph{Step 1: Align to the $z$-axis frame.} The hidden state of the sender is rotated into the bond frame,
\begin{equation}
  \label{eq:step1}
  \tilde{\mathbf{m}}_{ij} = \rho(A_{\hat{\mathbf{r}}_{ij}})\,\mathbf{h}_j.
\end{equation}

\emph{Step 2: Per-$|m|$ linear mixing.} $\mathrm{O}(2)$ symmetry around the $z$-axis forces the map to be block-diagonal in $|m|$, with one weight matrix applied identically to the $+m$ and $-m$ components. $\mathrm{SO}(2)$ alone would also allow an antisymmetric coupling between $+m$ and $-m$, as in eSCN \citep{passaro2023reducing} and EquiformerV2 \citep{liao2023equiformerv2}; the reflections remove it (App.~\ref{app:commutant}), and any reflection-equivariant linear edge message, \eg, a parity-respecting CG convolution, has the same form in the bond frame (App.~\ref{app:equivariance}). For each $|m|$, a learnable matrix $W^{(|m|)}$ mixes all degrees $|m| \leq \ell \leq L$ and channels:
\begin{equation}
  \label{eq:per_m}
  \bar{\mathbf{m}}_{ij}^{(\ell,m)} = \sum_{\ell'=|m|}^{L} W^{(|m|)}_{\ell\ell'}\, \tilde{\mathbf{m}}_{ij}^{(\ell',m)}, \quad |m| \leq \ell \leq L,
\end{equation}
where $W^{(|m|)}_{\ell\ell'} \in \mathbb{R}^{C \times C}$. Mixing degrees within a block remains reflection-equivariant because we use natural parity for every irrep, $p_\ell = (-1)^\ell$, so a reflection acts identically on every degree in the block (App.~\ref{app:commutant}).

\emph{Step 3: Align back.} The mixed state is rotated back into the global frame,
\begin{equation}
  \label{eq:step3}
  \hat{\mathbf{m}}_{ij} = \rho(A_{\hat{\mathbf{r}}_{ij}}^{-1})\,\bar{\mathbf{m}}_{ij}.
\end{equation}
We write the composed map $\mathbf{h}_j \mapsto \hat{\mathbf{m}}_{ij}$ as $\mathbf{W}(\hat{\mathbf{r}}_{ij})\,\mathbf{h}_j$, parameterised by $\{W^{(|m|)}\}_{|m|=0}^{L}$. It is independent of the aligner, since two aligners differ by an element of $\mathrm{Stab}(\hat{\mathbf{z}}) \cong \mathrm{O}(2)$, with which every block commutes (App.~\ref{app:well_defined}).

\paragraph{Incorporating distance via radial gating.} Since the weights of $\mathbf{W}(\hat{\mathbf{r}}_{ij})$ do not depend on distance, a bias-free MLP on a radial basis embedding of $d_{ij}$ outputs a gate $\mathbf{g}(d_{ij}) \in \mathbb{R}^{(L+1) \times C}$ with no output squashing (Sec.~\ref{sec:attention}), one scalar per $(\ell, c)$ shared across $m$, so that $\mathrm{diag}\bigl(\mathbf{g}(d_{ij})\bigr)$ commutes with $\rho(g)$ for every $g \in \mathrm{O}(3)$. The message from $j$ to $i$ is
\begin{equation}
  \label{eq:gated_o2}
  \mathbf{m}_{ij} = \mathrm{diag}\bigl(\mathbf{g}(d_{ij})\bigr) \cdot \mathbf{W}(\hat{\mathbf{r}}_{ij})\, \mathbf{h}_j.
\end{equation}
The gate costs $(L+1)C$ values per edge, far fewer than the $\sum_{|m|=0}^{L} \bigl(C\,(L+1-|m|)\bigr)^2$ entries that a fully distance-dependent block would require (App.~\ref{app:architecture}). The gated map is a deliberate simplification of the exact $\mathbf{T}$, which couples degrees with distance-dependent weights, and it is globally $\mathrm{O}(3)$-equivariant: conjugating a shared $\mathrm{O}(2)$-equivariant map by direction-dependent aligners gives $\mathbf{m}_{ij} \mapsto \rho(g)\,\mathbf{m}_{ij}$ under $g \in \mathrm{O}(3)$ (App.~\ref{app:equivariance}). In the bond frame, these maps are exactly the parity-respecting CG convolution paths with filter degrees up to $2L$, per channel pair (App.~\ref{app:equivariance}), so the operator spans the same family as a CG convolution with the spherical harmonics of the bond while never evaluating a CG coefficient; the radial gate factorises each path weight into a per-$(\ell, c)$ function of distance times a constant.

%===========================================================================
% Method
%===========================================================================
\section{The \textsc{AtomTrick} architecture}
\label{sec:method}

\begin{figure*}[t]
  \centering
  \hfill
  \subcaptionbox{\textsc{AtomTrick} architecture\label{fig:arch_overall}}%
    {\scalebox{0.88}{% Fig. 2(a): overall AtomTrick architecture.
\begin{tikzpicture}[
  x=1cm, y=1cm, font=\footnotesize,
  >={Stealth[length=4pt,width=3.4pt]},
  blk/.style={draw, line width=0.6pt, rounded corners=3pt,
              minimum width=3.45cm, minimum height=0.52cm,
              align=center, inner sep=2pt},
  tok/.style={draw, line width=0.6pt, rounded corners=3pt, fill=atkGrey,
              minimum height=0.5cm, inner xsep=4pt, inner ysep=2pt},
  addop/.style={draw, circle, line width=0.6pt, fill=white,
              minimum size=0.30cm, inner sep=0pt,
              path picture={\draw[line width=0.6pt]
                (path picture bounding box.north) -- (path picture bounding box.south)
                (path picture bounding box.west) -- (path picture bounding box.east);}},
  ln/.style={line width=0.6pt},
]
\definecolor{atkEmb}{RGB}{225,213,231}
\definecolor{atkNorm}{RGB}{255,242,204}
\definecolor{atkAttn}{RGB}{218,232,252}
\definecolor{atkFFN}{RGB}{213,232,212}
\definecolor{atkOut}{RGB}{255,230,204}
\definecolor{atkGrey}{RGB}{232,232,232}

% ---- input and embedding --------------------------------------------------
\node[tok]  (z)   at (0, 0)     {$z_i$};
\node[blk, fill=atkEmb, minimum height=0.78cm] (emb) at (0,-0.92)
  {Atom-type embedding\\[-1.5pt]{\scriptsize into $\ell{=}0$;\; $\ell{>}0$ channels start at $0$}};

% ---- repeated pre-norm block ----------------------------------------------
\node[blk, fill=atkNorm] (ln1)  at (0,-2.2) {Equivariant LayerNorm};
\node[blk, fill=atkAttn] (attn) at (0,-2.9) {Equivariant Attention};
\node[addop]             (add1) at (0,-3.5) {};
\node[blk, fill=atkNorm] (ln2)  at (0,-4.3) {Equivariant LayerNorm};
\node[blk, fill=atkFFN]  (ffn)  at (0,-5.0) {Gated FFN};
\node[addop]             (add2) at (0,-5.6) {};

% dashed frame around the block
\draw[dashed, line width=0.5pt, rounded corners=8pt] (-2.35,-1.5) rectangle (2.05,-5.95);
\node[anchor=south east, font=\small] at (2.0,-5.93) {$\times\,6$};

% ---- output head ------------------------------------------------------------
\node[blk, fill=atkNorm] (ln3) at (0,-6.55) {Equivariant LayerNorm};
\node[blk, fill=atkOut]  (mlp) at (0,-7.25) {MLP on $\ell{=}0$ channels $\to E_i$};
\node[tok]               (E)   at (0,-8.0) {$E=\sum_i E_i$};
\node[tok, anchor=west]  (F)   at (2.15,-8.0) {$\mathbf F_i=-\partial E/\partial\mathbf x_i$};

% geometry input to the attention
\node[tok, anchor=west] (geo) at (2.45,-2.9) {$\hat{\mathbf r}_{ij},\, d_{ij}$};

% ---- main path ---------------------------------------------------------------
\draw[ln,->] (z) -- (emb);
\draw[ln,->] (emb) -- (ln1);
\draw[ln,->] (ln1) -- (attn);
\draw[ln,->] (attn) -- (add1);
\draw[ln,->] (add1) -- (ln2);
\draw[ln,->] (ln2) -- (ffn);
\draw[ln,->] (ffn) -- (add2);
\draw[ln,->] (add2) -- (ln3);
\draw[ln,->] (ln3) -- (mlp);
\draw[ln,->] (mlp) -- (E);
\draw[ln,->] (E) -- node[above, font=\scriptsize, inner sep=1.5pt] {autograd} (F);
\draw[ln,->] (geo) -- (attn);

% ---- residual connections ---------------------------------------------------
\coordinate (b1) at (0,-1.72);
\coordinate (b2) at (0,-3.82);
\fill (b1) circle (1.1pt);
\fill (b2) circle (1.1pt);
\draw[ln,->] (b1) -| (-2.05,-3.5) -- (add1.west);
\draw[ln,->] (b2) -| (-2.05,-5.6) -- (add2.west);
\end{tikzpicture}}}%
  \hfill
  \subcaptionbox{Equivariant attention block\label{fig:arch_attention}}%
    {\scalebox{0.88}{% Fig. 2(b): equivariant attention block.
\begin{tikzpicture}[
  x=1cm, y=1cm, font=\footnotesize,
  >={Stealth[length=4pt,width=3.4pt]},
  op/.style={draw, line width=0.6pt, rounded corners=3pt, fill=white,
             minimum width=1.75cm, minimum height=0.5cm,
             align=center, inner sep=2pt},
  tok/.style={draw, line width=0.6pt, rounded corners=3pt, fill=atkGrey,
              minimum height=0.5cm, minimum width=0.9cm, inner xsep=4pt, inner ysep=2pt},
  mulop/.style={draw, circle, line width=0.6pt, fill=white,
              minimum size=0.30cm, inner sep=0pt,
              path picture={\draw[line width=0.6pt]
                (path picture bounding box.north west) -- (path picture bounding box.south east)
                (path picture bounding box.south west) -- (path picture bounding box.north east);}},
  sumop/.style={draw, circle, line width=0.6pt, fill=white,
              minimum size=0.36cm, inner sep=0pt, font=\footnotesize},
  ln/.style={line width=0.6pt},
  % a line that passes over another one with a small white gap
  over/.style={line width=0.6pt, preaction={draw=atkAttn, line width=3.2pt}},
]
\definecolor{atkAttn}{RGB}{218,232,252}
\definecolor{atkGrey}{RGB}{232,232,232}

% column x-positions: q = 0, k = 2.2, v = 4.3, edge direction = 5.5, radial = 6.6
% ---- panel ------------------------------------------------------------------
\fill[atkAttn, rounded corners=8pt] (-1.1,-0.55) rectangle (7.7,-7.55);
\draw[line width=0.6pt, rounded corners=8pt] (-1.1,-0.55) rectangle (7.7,-7.55);

% ---- inputs -----------------------------------------------------------------
\node[tok] (hi) at (0,0)    {$\mathrm{LN}(\mathbf h_i)$};
\node[tok] (hj) at (3.25,0) {$\mathrm{LN}(\mathbf h_j)$};
\node[tok] (r)  at (5.5,0) {$\hat{\mathbf r}_{ij}$};
\node[tok] (d)  at (6.6,0)  {$d_{ij}$};

% ---- projections ------------------------------------------------------------
\node[op] (Wq)  at (0,-1.1)   {O(3) Linear};
\node[op] (Wv)  at (4.3,-1.1) {O(2) Linear};
\node[op, minimum width=1.2cm] (rbf) at (6.6,-1.1) {RBF};
\node[op] (Wk)  at (2.2,-1.75) {O(2) Linear};
\node[op, minimum width=1.2cm] (gv) at (6.6,-2.4) {MLP};
\node[op, minimum width=1.2cm] (gk) at (6.6,-3.05) {MLP};
\node[mulop] (mv) at (4.3,-2.4) {};
\node[mulop] (mk) at (2.2,-3.05) {};

% ---- q, k, v and scores -----------------------------------------------------
\node[tok] (q)  at (0,-3.75)   {$\mathbf q_i$};
\node[tok] (k)  at (2.2,-3.75) {$\mathbf k_{ij}$};
\node[op, minimum width=2.1cm] (ip) at (1.1,-4.68)
      {$\langle \mathbf q_i,\mathbf k_{ij}\rangle/\sqrt{d_h}$};
\node[tok] (a)  at (1.1,-5.4)  {$\alpha_{ij}$};
\node[tok] (v)  at (4.3,-5.4)  {$\mathbf v_{ij}$};
\node[mulop] (ma) at (2.7,-6.0) {};
\node[sumop] (sum) at (2.7,-6.5) {$\Sigma$};
\node[anchor=west, font=\footnotesize] at (2.95,-6.5) {$\sum_{j\in\mathcal N(i)}$};
\node[op] (Wo) at (2.7,-7.05) {O(3) Linear};

% ---- output -----------------------------------------------------------------
\node[tok] (o) at (2.7,-8.1) {$\mathbf o_i$};

% ---- wires ------------------------------------------------------------------
% query
\draw[ln,->] (hi) -- (Wq);
\draw[ln,->] (Wq) -- (q);
% source features to both O(2)-linear maps
\draw[ln,->] (hj.west) -| (Wk.north);
\draw[ln,->] (hj.east) -| (Wv.north);
% edge direction to both O(2)-linear maps (edge frame)
\draw[ln] (r.south) -- (5.5,-1.1);
\draw[ln,->] (5.5,-1.1) -- (Wv.east);
\draw[ln] (5.5,-1.1) -- (5.5,-1.75);
\fill (5.5,-1.1) circle (1.1pt);
% value path (drawn before the k-direction wire so that wire passes over it)
\draw[ln,->] (Wv) -- (mv);
\draw[ln,->] (mv) -- (v);
\draw[over,->] (5.5,-1.75) -- (Wk.east);
% distance: one radial basis, separate gate MLPs for k and v
\draw[ln,->] (d) -- (rbf);
\draw[ln,->] (rbf) -- (gv);
\draw[ln,->] (rbf.east) -- (7.45,-1.1) |- (gk.east);
\draw[ln,->] (gv) -- node[above, font=\footnotesize, inner sep=1.5pt] {$\mathbf g_v$} (mv);
\draw[over,->] (gk) -- node[above, font=\footnotesize, inner sep=1.5pt, pos=0.18] {$\mathbf g_k$} (mk);
% key path
\draw[ln,->] (Wk) -- (mk);
\draw[ln,->] (mk) -- (k);
% scores
\draw[ln] (q.south) -- (0,-4.18) -- (2.2,-4.18) -- (k.south);
\draw[ln,->] (1.1,-4.18) -- (ip.north);
\draw[ln,->] (ip) -- (a);
% weighted sum
\draw[ln,->] (a.south) |- (ma.west);
\draw[ln,->] (v.south) |- (ma.east);
\draw[ln,->] (ma) -- (sum);
\draw[ln,->] (sum) -- (Wo);
\draw[ln,->] (Wo) -- (o);
\end{tikzpicture}}}%
  \hfill\null
  \caption{\textbf{(a)}~Overall architecture: atom-type embedding into the $\ell{=}0$ channels ($\ell{>}0$ channels start at zero), $T$ pre-norm attention and gated feed-forward blocks, a final LayerNorm and an MLP on the $\ell{=}0$ channels; forces by automatic differentiation. Every LayerNorm is the shared equivariant RMS norm of Sec.~\ref{sec:network}. \textbf{(b)}~Equivariant attention block, drawn for one head (head index omitted); the $H$ per-head sums are concatenated before the output map $\mathbf{W}_o$ (Eq.~\eqref{eq:attention}). Queries are $\mathrm{O}(3)$-linear in the normalised state of atom $i$; keys and values are gated $\mathrm{O}(2)$-linear maps (Eq.~\eqref{eq:gated_o2}) of the normalised state of atom $j$, with separate radial gates $\mathbf{g}_k,\mathbf{g}_v$ from one shared radial basis of $d_{ij}$. The weights $\alpha_{ij}$ (Eq.~\eqref{eq:attention}) are not normalised over neighbours.}
  \label{fig:architecture}
\end{figure*}
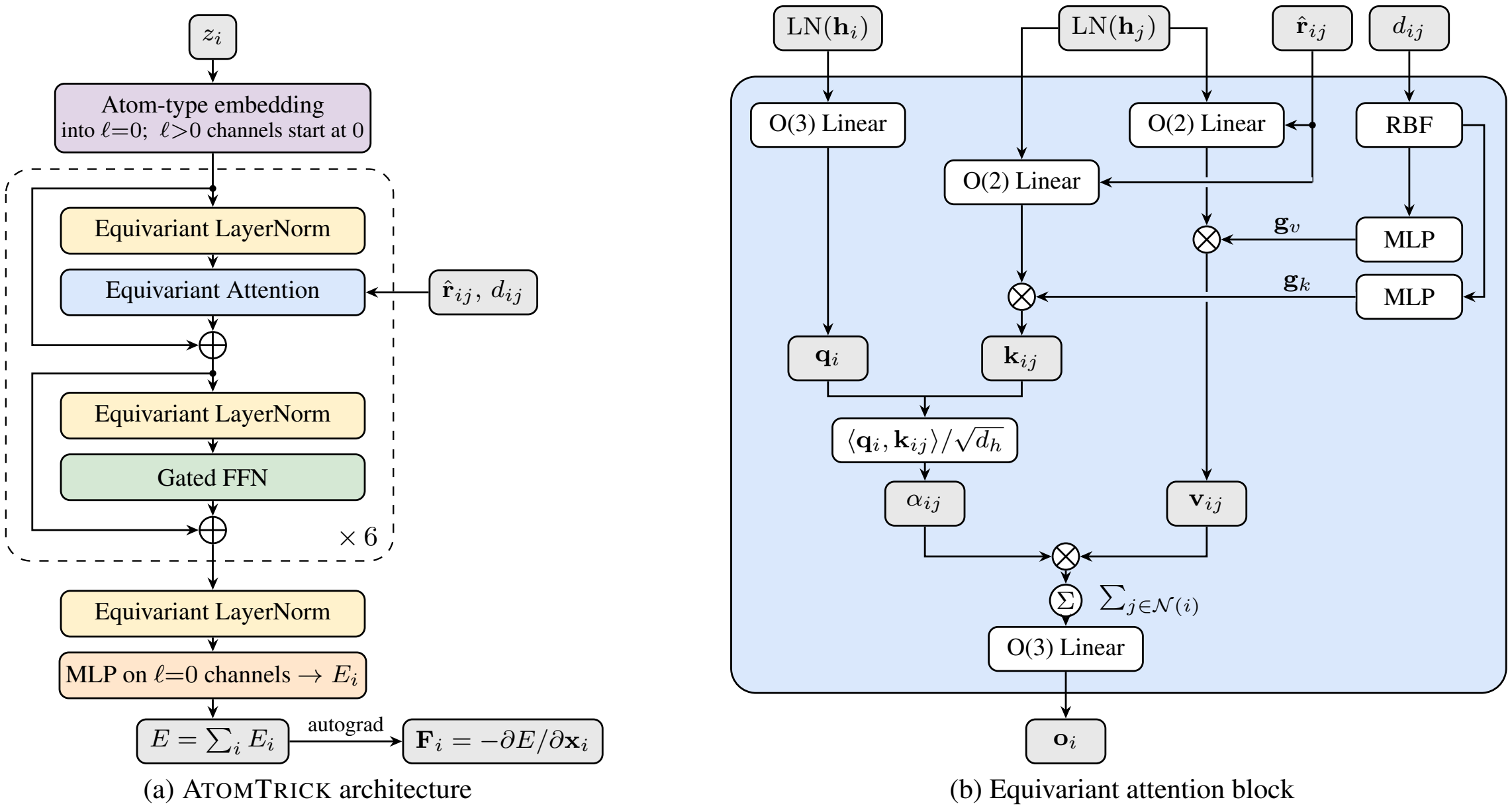

\textsc{AtomTrick} is an equivariant transformer whose keys and values are the gated $\mathrm{O}(2)$-equivariant operator of Sec.~\ref{sec:theory} (Fig.~\ref{fig:architecture}). Widths, depth, initialisation and parameter counts are given in App.~\ref{app:architecture}, and the hyperparameters are listed in Table~\ref{tab:hparams}.

\subsection{Equivariant multi-head attention}
\label{sec:attention}

With the edge convention of Sec.~\ref{sec:translation}, the neighbourhood $\mathcal{N}(i)$ contains every atom $j \neq i$ within the cutoff radius $r_c$, and queries, keys and values act on the normalised state $\bar{\mathbf{h}} = \mathrm{LN}(\mathbf{h})$.

\paragraph{Queries, keys and values.} The query depends on atom $i$ alone and is an $\mathrm{O}(3)$-equivariant linear map \citep{thomas2018tensor}, by Schur's lemma one $C \times C$ matrix per degree $\ell$ shared across $m$,
\begin{equation}
  \label{eq:query}
  \mathbf{q}_i = \mathbf{W}_q\, \bar{\mathbf{h}}_i.
\end{equation}
Keys and values encode atom $j$'s environment as seen from atom $i$, so each is a gated $\mathrm{O}(2)$-equivariant operator (Eq.~\eqref{eq:gated_o2}) with its own weights and radial gate:
\begin{equation}
  \label{eq:key-value}
  \begin{aligned}
  \mathbf{k}_{ij} &= \mathrm{diag}\bigl(\mathbf{g}_k(d_{ij})\bigr) \cdot \mathbf{W}_k(\hat{\mathbf{r}}_{ij})\, \bar{\mathbf{h}}_j, \\
  \mathbf{v}_{ij} &= \mathrm{diag}\bigl(\mathbf{g}_v(d_{ij})\bigr) \cdot \mathbf{W}_v(\hat{\mathbf{r}}_{ij})\, \bar{\mathbf{h}}_j.
  \end{aligned}
\end{equation}
One radial basis per layer, of learnable exponential-normal functions multiplied by a cosine cutoff \citep{unke2019physnet,tholke2022equivariant}, feeds separate bias-free MLPs without output nonlinearity for $\mathbf{g}_k, \mathbf{g}_v \in \mathbb{R}^{(L+1)\times C}$. Because the cutoff function and its derivative vanish at $r_c$, the MLPs have no biases and $\mathrm{SiLU}(0) = 0$, every key and value vanishes with zero slope as $d_{ij} \to r_c$, so the energy is continuously differentiable when atoms cross the cutoff. The gates depend on distance only; the chemical elements enter through the states $\bar{\mathbf{h}}_j$.

\paragraph{Edge frame.} The aligner $A_{\hat{\mathbf{r}}}$ in Eq.~\eqref{eq:gated_o2} is a proper rotation built from $\hat{\mathbf{r}}_{ij}$ and a fixed auxiliary vector, with the real Wigner-$D$ matrices evaluated in a pole-free form, so that the forces are equivariant up to round-off for every edge direction (App.~\ref{app:architecture}). By App.~\ref{app:well_defined}, keys and values do not depend on the rotation about the edge axis that this construction selects; because the operator is not even in $\hat{\mathbf{r}}_{ij}$, the direction convention $\mathbf{r}_{ij} = \mathbf{x}_i - \mathbf{x}_j$ is part of the model definition (App.~\ref{app:equivariance}).

\paragraph{Attention weights and aggregation.} The $C$ channels of every degree are split evenly over $H$ heads of $d_h$ components each. The weight of edge $(i,j)$ in head $h$ is the unnormalised scaled dot product
\begin{equation}
  \label{eq:attention}
  \alpha^h_{ij} = \frac{\langle \mathbf{q}^h_i,\, \mathbf{k}^h_{ij} \rangle}{\sqrt{d_h}}, \qquad
  \mathbf{o}_i = \mathbf{W}_o \bigoplus_{h=1}^{H} \sum_{j \in \mathcal{N}(i)} \alpha^h_{ij}\, \mathbf{v}^h_{ij},
\end{equation}
where $\langle \cdot, \cdot \rangle$ is $\mathrm{O}(3)$-invariant because $\mathbf{q}_i$ and $\mathbf{k}_{ij}$ transform under the same orthogonal representation, and $\mathbf{W}_o$ is $\mathrm{O}(3)$-linear like $\mathbf{W}_q$. The weights are left unnormalised over neighbours, which keeps the energy continuous at $r_c$ (a softmax over $\mathcal{N}(i)$ would break this; App.~\ref{app:architecture}) and is more accurate in our ablation (Sec.~\ref{sec:ablations}). One layer is pairwise at the message level; stacking builds many-body dependence, since after the first layer $\mathbf{h}_j$ already aggregates $j$'s neighbourhood (App.~\ref{app:architecture}).

\begin{table*}[t]
  \caption{rMD17 test errors: energy MAE ($E$, meV) and force MAE ($F$, meV/\AA{}). \textsc{AtomTrick}: split~1 (1{,}000 test structures); standard deviations over seeds in Table~\ref{tab:rmd17_full}. Baselines are published values (TensorNet: its two-layer model; GotenNet converted from kcal/mol, $\times 43.364$); GotenNet averages the five official splits and TensorNet five random 950/50 splits. Best value per row in \textbf{bold} at the printed precision; \textsc{AtomTrick} values are rounded from unrounded means (\eg, naphthalene $E$, 0.14999\,meV, prints as 0.1 here and as 0.150 in Table~\ref{tab:rmd17_full}).}
  \label{tab:rmd17}
  \centering
  \footnotesize
  \setlength{\tabcolsep}{4.2pt}
  \begin{tabular}{@{}l*{14}{c}@{}}
    \toprule
    & \multicolumn{2}{c}{NequIP} & \multicolumn{2}{c}{Allegro} & \multicolumn{2}{c}{BOTNet} & \multicolumn{2}{c}{MACE} & \multicolumn{2}{c}{TensorNet} & \multicolumn{2}{c}{GotenNet} & \multicolumn{2}{c}{\textsc{AtomTrick}} \\
    \cmidrule(lr){2-3}\cmidrule(lr){4-5}\cmidrule(lr){6-7}\cmidrule(lr){8-9}\cmidrule(lr){10-11}\cmidrule(lr){12-13}\cmidrule(l){14-15}
    Molecule & $E$ & $F$ & $E$ & $F$ & $E$ & $F$ & $E$ & $F$ & $E$ & $F$ & $E$ & $F$ & $E$ & $F$ \\
    \midrule
    Aspirin        & 2.3  & 8.2 & 2.3 & 7.3 & 2.3  & 8.5 & 2.2 & 6.6 & 2.4  & 8.9 & 1.6 & 5.7 & \textbf{1.4} & \textbf{4.9} \\
    Azobenzene     & 0.7  & 2.9 & 1.2 & 2.6 & 0.7  & 3.3 & 1.2 & 3.0 & 0.7  & 3.1 & 0.5 & 2.1 & \textbf{0.4} & \textbf{1.8} \\
    Benzene        & 0.04 & 0.3 & 0.3 & \textbf{0.2} & 0.03 & 0.3 & 0.4 & 0.3 & \textbf{0.02} & 0.3 & \textbf{0.02} & \textbf{0.2} & 0.03 & \textbf{0.2} \\
    Ethanol        & 0.4  & 2.8 & 0.4 & 2.1 & 0.4  & 3.2 & 0.4 & 2.1 & 0.5  & 3.5 & \textbf{0.3} & 2.1 & \textbf{0.3} & \textbf{1.9} \\
    Malonaldehyde  & 0.8  & 5.1 & 0.6 & 3.6 & 0.8  & 5.8 & 0.8 & 4.1 & 0.8  & 5.4 & 0.6 & 3.6 & \textbf{0.5} & \textbf{3.3} \\
    Naphthalene    & 0.2  & 1.3 & 0.5 & 0.9 & 0.2  & 1.8 & 0.5 & 1.6 & 0.2  & 1.6 & 0.2 & 1.0 & \textbf{0.1} & \textbf{0.8} \\
    Paracetamol    & 1.4  & 5.9 & 1.5 & 4.9 & 1.3  & 5.8 & 1.3 & 4.8 & 1.3  & 5.9 & 0.9 & 4.0 & \textbf{0.8} & \textbf{3.5} \\
    Salicylic acid & 0.7  & 4.0 & 0.9 & 2.9 & 0.8  & 4.3 & 0.9 & 3.1 & 0.8  & 4.6 & 0.6 & 3.0 & \textbf{0.5} & \textbf{2.7} \\
    Toluene        & 0.3  & 1.6 & 0.4 & 1.8 & 0.3  & 1.9 & 0.5 & 1.5 & 0.3  & 1.7 & \textbf{0.2} & 1.1 & \textbf{0.2} & \textbf{0.9} \\
    Uracil         & 0.4  & 3.1 & 0.6 & \textbf{1.8} & 0.4  & 3.2 & 0.5 & 2.1 & 0.4  & 3.1 & \textbf{0.3} & \textbf{1.8} & \textbf{0.3} & 2.1 \\
    \bottomrule
  \end{tabular}
\end{table*}

\subsection{Overall network architecture}
\label{sec:network}

\paragraph{Embedding.} A learned embedding of the atomic number $z_i$ fills the $C$ scalar channels; all $\ell > 0$ channels start at zero and are first populated by the value path of the first attention layer, whose $|m| = 0$ block carries the scalars into features along $\hat{\mathbf{r}}_{ij}$ (App.~\ref{app:architecture}). Hidden states carry degrees up to $L$ with natural-parity irreps.

\paragraph{Layers.} The embedded states pass through $T$ identical pre-norm blocks, each of which first lets every atom attend to its neighbours and then transforms each atom on its own:
\begin{equation}
  \label{eq:block}
  \begin{aligned}
  \mathbf{h}_i &\leftarrow \mathbf{h}_i + \mathrm{Attn}\bigl(\mathrm{LN}(\mathbf{h})\bigr)_i, \\
  \mathbf{h}_i &\leftarrow \mathbf{h}_i + \mathrm{FFN}\bigl(\mathrm{LN}(\mathbf{h}_i)\bigr).
  \end{aligned}
\end{equation}
Every block and every LayerNorm has its own parameters. The attention is that of Sec.~\ref{sec:attention}. The feed-forward network is a gated equivariant MLP \citep{weiler20183d}: a bias-free $\mathrm{O}(3)$-linear up-projection expands the normalised state into scalars, one gate per hidden channel and degree, and higher-degree features; the scalars pass through a SiLU, each higher-degree feature is scaled by its sigmoid gate, and a bias-free down-projection returns to $C$ channels. Every nonlinearity therefore acts on invariants, which preserves equivariance (Eq.~\eqref{eq:ffn}). The LayerNorm is a shared equivariant RMS norm \citep{ba2016layer}: it subtracts the mean of the scalar channels from the scalar channels only, divides every component by a single root mean square taken over all degrees, channels and $m$, and applies a scale shared across $m$ and an offset on the scalars. Both statistics are invariant, so the map is equivariant, and because there is one root mean square for all degrees, no degree is rebalanced against the others (Eq.~\eqref{eq:layernorm}). These offsets are the only biases in the network: all linear maps are bias-free, and the $\mathrm{O}(3)$- and $\mathrm{O}(2)$-linear weights are initialised from $\mathcal{N}(0, 1/\text{fan-in})$ (App.~\ref{app:architecture}).

\paragraph{Output.} After the last block, a final LayerNorm is applied and the energy is read out from the scalar channels alone: a small MLP maps the normalised $\ell = 0$ features of each atom to a per-atom energy $E_i$, and the total energy is their sum, $E = \sum_i E_i$. The forces are not predicted separately but obtained as $\mathbf{F}_i = -\nabla_{\mathbf{x}_i} E$ by automatic differentiation through the whole network, so the force field is conservative by construction.

%===========================================================================
% Experiments
%===========================================================================
\section{Experiments}
\label{sec:experiments}

\subsection{Experimental setup}
\label{sec:setup}

\paragraph{Datasets.} rMD17~\citep{christensen2020role} contains 100{,}000 DFT conformations of each of ten small molecules; we train on its official split~1 and test on the official 1{,}000-structure test split (App.~\ref{app:data}). MD22~\citep{chmiela2023accurate} contains seven systems with 42 to 370 atoms; we draw one random split with its training-set sizes and test on all remaining frames (Table~\ref{tab:md22_splits}). For a broader chemical space, we train on the SPICE data~\citep{eastman2023spice} released with MACE-OFF23~\citep{kovacs2025maceoff,moore2024maceoffdata} (neutral molecules, ten elements), holding out a random, structure-level 5\% for validation, and evaluate on the released test file after removing the 126 structures whose DFT labels exceed the force thresholds MACE-OFF applies to its SPICE~2 training data (App.~\ref{app:spice}).

\paragraph{Baselines.} On rMD17 we compare with NequIP~\citep{batzner20223}, Allegro~\citep{musaelian2023learning}, BOTNet~\citep{batatia2025design}, MACE~\citep{batatia2022mace}, TensorNet~\citep{simeon2023tensornet} and GotenNet~\citep{aykent2025gotennet}; on MD22 with sGDML~\citep{chmiela2018towards,chmiela2023accurate}, Allegro, MACE~\citep{batatia2022mace,kovacs2023evaluation}, Equiformer~\citep{liao2022equiformer}, ViSNet~\citep{wang2024enhancing} and GotenNet-B, as reported by \citet{aykent2025gotennet}; and on SPICE with the published MACE-OFF23 models~\citep{kovacs2025maceoff}. Baseline accuracies are published values; all latency and memory measurements are our own, in the same precision (App.~\ref{app:efficiency}).

\paragraph{Training and evaluation.} Every \textsc{AtomTrick} model uses the configuration of Sec.~\ref{sec:method} (3.73M parameters), trained and evaluated in full fp32 with AdamW~\citep{loshchilov2019adamw} and one recipe; only SPICE differs, in batch size, number of steps, a second energy-weighted stage and fitted reference energies (App.~\ref{app:training}). Checkpoints are selected by validation loss and errors are reported on the test split; the main rMD17 results and the $\mathrm{SO}(2)$ control average three seeds, and every other result is a single run (App.~\ref{app:training}). The force MAE is per Cartesian component; App.~\ref{app:full_results} adds the rotation-invariant per-atom error $F_{L2}$.

\begin{table*}[t]
  \caption{MD22 test force MAE (meV/\AA{}; test = all frames not used for training or validation). \textsc{AtomTrick}: one configuration for all systems. Baselines from Table~3 of \citet{aykent2025gotennet}, converted from kcal/mol ($\times 43.364$); $^\dagger$not in that table, from Table~I of \citet{kovacs2023evaluation} (same MACE model; one decimal there). Best per row in \textbf{bold}. Energies and $F_{L2}$: App.~\ref{app:full_results}.}
  \label{tab:md22}
  \centering
  \footnotesize
  \setlength{\tabcolsep}{5pt}
  \begin{tabular}{@{}lrccccccc@{}}
    \toprule
    System & Atoms & sGDML & Allegro & MACE & Equiformer & ViSNet & GotenNet-B & \textsc{AtomTrick} \\
    \midrule
    Ac-Ala3-NHMe           & 42  & 34.55 & 4.63  & 3.80 & 3.49  & 4.21  & 2.46 & \textbf{2.11} \\
    DHA                    & 56  & 32.41 & 3.17  & 2.80 & 2.19  & 2.90  & 1.83 & \textbf{1.81} \\
    Stachyose              & 87  & 29.24 & 4.21  & 3.80 & 2.75  & 3.77  & \textbf{1.85} & 1.96 \\
    AT-AT                  & 60  & 29.97 & 4.13  & 4.30 & 4.16  & 4.64  & \textbf{2.07} & 2.12 \\
    AT-AT-CG-CG            & 118 & 30.48 & 5.55  & 5.00 & 5.43  & 6.78  & 3.23 & \textbf{2.83} \\
    Buckyball catcher      & 148 & 29.57 & 3.85  & 3.7$^\dagger$ & 4.83  & 5.79  & 3.42 & \textbf{2.30} \\
    Double-walled nanotube & 370 & 22.68 & 14.87 & 12.0$^\dagger$ & 11.91 & 17.17 & \textbf{8.19} & 8.78 \\
    \bottomrule
  \end{tabular}
\end{table*}

\begin{table}[t]
  \caption{SPICE MAE on the force-filtered test set ($E$: meV/atom, $F$: meV/\AA{}; $N$: structures). MACE-OFF23-L: published values \citep[SI Table~S1]{kovacs2025maceoff}. MACE-OFF23-S/M: Table~\ref{tab:spice_full}.}
  \label{tab:spice}
  \centering
  \footnotesize
  \setlength{\tabcolsep}{4pt}
  \begin{tabular}{@{}lrcccc@{}}
    \toprule
    & & \multicolumn{2}{c}{MACE-OFF23-L} & \multicolumn{2}{c}{\textsc{AtomTrick}} \\
    \cmidrule(lr){3-4}\cmidrule(l){5-6}
    Subset & $N$ & $E$ & $F$ & $E$ & $F$ \\
    \midrule
    PubChem              & 33{,}967 & 0.88 & 14.75 & 0.37 & 7.99 \\
    DES370K Monomers     & 889      & 0.59 & 6.58  & 0.26 & 3.98 \\
    DES370K Dimers       & 13{,}908 & 0.54 & 6.62  & 0.35 & 4.62 \\
    Dipeptides           & 1{,}025  & 0.42 & 10.19 & 0.20 & 6.14 \\
    Solvated amino acids & 52       & 0.98 & 19.43 & 0.47 & 14.94 \\
    Water                & 84       & 0.83 & 13.57 & 0.51 & 10.74 \\
    QMugs                & 144      & 0.45 & 16.93 & 0.23 & 8.73 \\
    \midrule
    All (pooled)         & 50{,}069 & --   & --    & 0.36 & 7.44 \\
    \bottomrule
  \end{tabular}
\end{table}

\subsection{Revised MD17}
\label{sec:rmd17}

\textsc{AtomTrick} has the lowest force MAE on eight of ten molecules and the lowest or joint-lowest energy MAE on nine at the printed precision (Table~\ref{tab:rmd17}). Averaged over molecules, both its force and its energy MAE are below those of GotenNet, the strongest baseline (our split~1 against its five-split mean), and its force MAE is below that of NequIP, BOTNet and TensorNet on every molecule and at or below MACE's on every molecule (per-molecule comparison in App.~\ref{app:full_results}).

\subsection{MD22}
\label{sec:md22}

\textsc{AtomTrick} has a lower force MAE than sGDML, Allegro, MACE, Equiformer and ViSNet on all seven systems, and the lowest of all models on four (Table~\ref{tab:md22}), with the largest margin on the buckyball catcher; one configuration and recipe serve all seven systems. Per-system margins, energies and $F_{L2}$ are given in App.~\ref{app:full_results}.

\subsection{SPICE}
\label{sec:spice}

\textsc{AtomTrick} has lower energy and force MAEs than the published MACE-OFF23-L values on all seven subsets (Table~\ref{tab:spice}), by at least a third for energies and a fifth for forces, and in both MAE and RMSE it is below MACE-OFF23-S, \mbox{-M} and~\mbox{-L} on every subset at the two-decimal precision of the published values (Table~\ref{tab:spice_full}). The MACE-OFF23 values are the published ones (App.~\ref{app:spice}). One checkpoint is used for every subset.

\begin{table*}[t]
  \caption{rMD17 ablations of \textsc{AtomTrick}: molecule-averaged test MAE ($E$: meV; $F$, $F_{L2}$: meV/\AA{}). Each row changes one setting of the full model (first row); the changed setting is in \textbf{bold}. The first two rows report mean$_{\pm\text{std}}$ over seeds (sample std of the per-seed molecule averages). K/V: the key and value maps; attention: normalisation of the weights $\alpha_{ij}$ over neighbours; LayerNorm: shared across degrees (Eq.~\eqref{eq:layernorm}) or per degree.}
  \label{tab:ablation}
  \centering
  \footnotesize
  \setlength{\tabcolsep}{7pt}
  \begin{tabular}{@{}ccllll ccc@{}}
    \toprule
    $L_{\max}$ & Layers & K/V & Attention & LayerNorm & Params & $E$ & $F$ & $F_{L2}$ \\
    \midrule
    3 & 6 & $\mathrm{O}(2)$ & none & shared & 3.73M & $0.45_{\pm.01}$ & $2.23_{\pm.02}$ & $4.48_{\pm.04}$ \\
    3 & 6 & {\boldmath$\mathrm{SO}(2)$} & none & shared & 4.42M & $0.67_{\pm.01}$ & $3.16_{\pm.01}$ & $6.35_{\pm.03}$ \\
    3 & 6 & {\boldmath$\mathrm{O}(3)$} & none & shared & 2.45M & 9.47 & 19.30 & 38.74 \\
    \midrule
    3 & 6 & $\mathrm{O}(2)$ & \textbf{softmax} & shared & 3.73M & 1.14 & 2.43 & 4.89 \\
    3 & 6 & $\mathrm{O}(2)$ & none & \textbf{per-degree} & 3.73M & 0.52 & 2.56 & 5.16 \\
    \midrule
    \textbf{2} & 6 & $\mathrm{O}(2)$ & none & shared & 2.40M & 0.48 & 2.42 & 4.87 \\
    \textbf{1} & 6 & $\mathrm{O}(2)$ & none & shared & 1.42M & 0.68 & 3.27 & 6.58 \\
    \midrule
    3 & \textbf{4} & $\mathrm{O}(2)$ & none & shared & 2.52M & 0.47 & 2.35 & 4.74 \\
    3 & \textbf{8} & $\mathrm{O}(2)$ & none & shared & 4.94M & 0.43 & 2.12 & 4.27 \\
    3 & \textbf{12} & $\mathrm{O}(2)$ & none & shared & 7.37M & 0.41 & 2.08 & 4.18 \\
    \bottomrule
  \end{tabular}
\end{table*}

\subsection{Ablations}
\label{sec:ablations}

Table~\ref{tab:ablation} ablates \textsc{AtomTrick} on rMD17 one component at a time (variant definitions: App.~\ref{app:architecture}; per-molecule values and seed-to-seed variation: App.~\ref{app:full_results}).

\paragraph{\boldmath$\mathrm{O}(2)$ versus $\mathrm{SO}(2)$.} The reflection constraint is the most important component. Relaxing it to $\mathrm{SO}(2)$, which adds a zero-initialised antisymmetric $\pm m$ coupling to each per-$|m|$ key and value block and leaves the model $\mathrm{SO}(3)$- but not $\mathrm{O}(3)$-equivariant (App.~\ref{app:commutant}), raises the force MAE by 41.8\% and the energy MAE by about half despite having more parameters. The $\mathrm{O}(2)$ model is more accurate on all ten molecules for both quantities and in every seed-paired comparison (per-molecule margins in Table~\ref{tab:rmd17_full}).

\paragraph{Other components.} Softmax attention in place of the unnormalised weights of Eq.~\eqref{eq:attention} and a per-degree LayerNorm in place of the shared one both lower accuracy, the former mainly in energy. $\mathrm{O}(3)$-linear keys and values are worse on every molecule, by an order of magnitude on average, because that variant never populates its $\ell>0$ channels and is effectively invariant (App.~\ref{app:architecture}). Accuracy improves with $L_{\max}$ and with depth: the 8- and 12-layer models lower the force MAE on all ten molecules and are the most accurate in the table, and six layers is our trade-off against training cost (App.~\ref{app:training}). The smallest changes in the table, such as the energy MAE at $L_{\max}=2$ or with four layers, are within run-to-run variation (App.~\ref{app:full_results}).

\subsection{Efficiency}
\label{sec:efficiency}

\begin{figure}[b]
  \centering
  \input{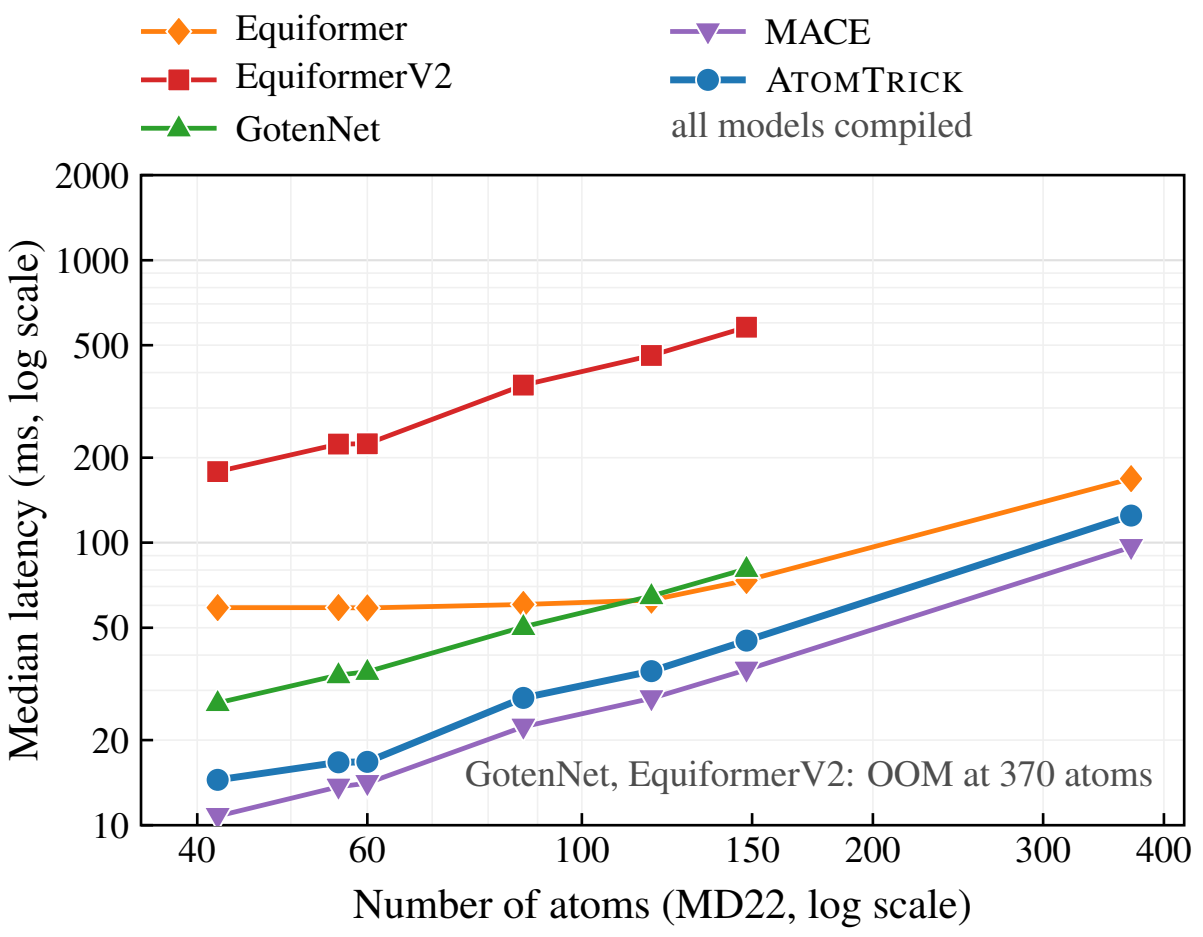}
  \caption{Median latency (energy and autograd forces) on MD22 at batch size 4, one H100, with every model compiled (App.~\ref{app:efficiency}). GotenNet and EquiformerV2 run out of memory on the nanotube. rMD17 and batch size 1: Table~\ref{tab:efficiency}.}
  \label{fig:latency}
\end{figure}

With every model compiled, \textsc{AtomTrick} is faster than Equiformer~\citep{liao2022equiformer} and EquiformerV2~\citep{liao2023equiformerv2} in every setting and than GotenNet in most, second only to MACE (Fig.~\ref{fig:latency}, Table~\ref{tab:efficiency}). We measure latency, throughput and peak memory on all 17 rMD17 and MD22 systems at batch sizes 1 and 4 on one H100; the protocol and the two compilation recipes per baseline are given in App.~\ref{app:efficiency}.

The margin is 1.4--4.4$\times$ against Equiformer and 7.5--13.4$\times$ against EquiformerV2. Against GotenNet, \textsc{AtomTrick} is faster in every setting but one, the 42-atom Ac-Ala3-NHMe at batch size 1, where GotenNet is slightly faster; on the nanotube at batch size 4, GotenNet and EquiformerV2 run out of memory. Compiled MACE remains faster, by about 3$\times$ on the rMD17 molecules and by 1.3--1.4$\times$ on the 370-atom nanotube, so the gap closes with system size. Equiformer and EquiformerV2 keep a large, roughly size-independent per-call cost after compilation, so most of their gap to \textsc{AtomTrick} on small systems is per-call overhead rather than the interaction operator (App.~\ref{app:efficiency}). Equiformer, an $L=2$ model, has the lowest peak memory and \textsc{AtomTrick} the second lowest, below MACE in every setting and about half of MACE's on the nanotube at batch size 4 (Table~\ref{tab:efficiency_mem}).

\subsection{Molecular dynamics stability}
\label{sec:md}

Over 1\,ns of NVE and Langevin NVT dynamics, \textsc{AtomTrick} is stable. We simulate Ac-Ala3-NHMe at 300\,K with OpenMM~\citep{eastman2024openmm8}, driving the integrator with the MD22 model of Table~\ref{tab:md22} (App.~\ref{app:md}). Both runs complete the full nanosecond. The fitted NVE energy drift is $-0.17 \pm 0.16$\,meV/atom/ns, consistent with zero, and in NVT the temperature fluctuations match the canonical value, the temperature does not drift, and its mean lies within 11\,K of the 300\,K setpoint. The Ramachandran class populations, pooled over the three residues, are concentrated in the C7 and $\alpha_R$ regions, with the C7 hydrogen bond present in about four fifths of the C7 samples.
%===========================================================================
% Discussion
%===========================================================================
\section{Discussion}
\label{sec:discussion}

\paragraph{Why the attention weights are not normalised.} In the environment-function reading, the message from atom $j$ is built from $j$'s environment re-expressed about atom $i$, and its weight is determined by the pair alone: by the orientation of the bond through the $\mathrm{O}(2)$-linear operator and by the distance through the radial gate, which vanishes smoothly at the cutoff. Physical interactions have the same form: the energy of a configuration is a sum of pair and many-body terms, and the contribution of one neighbour does not shrink because other atoms happen to be present. A softmax over the neighbourhood would impose exactly such a dependence, dividing each contribution by a partition function over all neighbours, and it would also make the energy discontinuous at the cutoff, because an atom entering the neighbourhood with score zero still adds $e^{0}$ to the denominator (App.~\ref{app:architecture}). The unnormalised weights of Eq.~\eqref{eq:attention} keep the message additive and continuous, and the ablation confirms the choice: the softmax variant has a 2.5$\times$ higher energy MAE and a 9\% higher force MAE (Table~\ref{tab:ablation}). Attention in \textsc{AtomTrick} is thus a learned, geometry-dependent interaction strength rather than a probability distribution over neighbours.

\paragraph{Towards activations on the environment function.} The interaction operator of \textsc{AtomTrick} follows from reading the hidden state as the expansion of a function on $\mathbb{R}^3$, but its nonlinearity and LayerNorm still act on the irrep coefficients, through a gated equivariant MLP and a shared RMS norm (Sec.~\ref{sec:network}), rather than on the function they represent. An activation that is consistent with our reading would act pointwise on the environment function itself. The $S^2$ activation of eSCN~\citep{passaro2023reducing} and EquiformerV2~\citep{liao2023equiformerv2}, which samples the angular part of the state on a spherical grid, applies a pointwise nonlinearity and projects back onto the spherical harmonics, is a popular step in this direction, but it requires a grid transform per atom and layer whose cost grows quickly with the grid resolution and the maximum degree, and it covers only the angular part of the function. Designing an activation that acts on the full radial--angular environment function at a cost comparable to a coefficient-wise nonlinearity, and a normalisation that is defined in the same function space, is the direction we consider most promising, and we leave it to future work.

%===========================================================================
% Conclusion
%===========================================================================
\section{Conclusion}
\label{sec:conclusion}

We have argued that an interatomic message in an equivariant force field should be read as a change of origin, the re-expression of one atom's environment function about another, followed by a map that extracts the sender's influence from the re-expressed function. This reading gives the message a physical meaning and fixes the symmetry of the interaction to the $\mathrm{O}(2)$ stabiliser of the bond axis, which forbids the antisymmetric $\pm m$ coupling that edge-aligned $\mathrm{SO}(2)$ layers allow. \textsc{AtomTrick} turns this principle into a CG-free equivariant transformer whose keys and values are learned, radially gated $\mathrm{O}(2)$-linear maps in the bond frame, with $\mathrm{O}(3)$-equivariant energies and conservative forces. With one architecture, it matches or improves on strong equivariant baselines on rMD17, MD22 and SPICE, is faster than the equivariant transformers it is compared with in nearly every setting, and runs stable nanosecond dynamics. Beyond this architecture, the environment-function view offers a principled way to ask which operations a network on atomic environments should contain.

\pdfbookmark[1]{Acknowledgments}{acknowledgments}
%===========================================================================
% Acknowledgments
%===========================================================================
\section*{Acknowledgments}
This work was supported in part through the NYU IT High Performance Computing resources and services.

{
    \small
    \pdfbookmark[1]{References}{references}
    \bibliographystyle{ieeenat_fullname}
    \bibliography{references}
}

% Supplementary material, appended after the references (arXiv version).
\clearpage
\maketitlesupplementary
\pdfbookmark[0]{Supplementary Material}{supplementary}
%===========================================================================
% Appendix: theory, architecture, training and data
%===========================================================================
\appendix
\setcounter{figure}{0}\renewcommand{\thefigure}{A\arabic{figure}}
\setcounter{table}{0}\renewcommand{\thetable}{A\arabic{table}}

\section{\texorpdfstring{Well-definedness of the $\boldsymbol{\mathrm{O}(2)}$-equivariant linear map}{Well-definedness of the O(2)-equivariant linear map}}
\label{app:well_defined}

\paragraph{Conventions.} Throughout the appendix, an edge $(i,j)$ carries a message from the sender $j$ to the receiver $i$, with $\mathbf{r}_{ij} = \mathbf{x}_i - \mathbf{x}_j$, $d_{ij} = \|\mathbf{r}_{ij}\|$ and $\hat{\mathbf{r}}_{ij} = \mathbf{r}_{ij}/d_{ij}$; this is the convention of the released code. Apps.~\ref{app:well_defined}--\ref{app:equivariance} hold for any fixed unit vector $\hat{\mathbf{r}}$, so we drop the edge subscripts and write $\tilde{\mathbf{m}}$, $\bar{\mathbf{m}}$ and $\hat{\mathbf{m}}$ for the outputs of Steps~1--3 of Sec.~\ref{sec:translation} applied to the sender state $\mathbf{h}_j$. The sign convention matters only because the operator is not even in $\hat{\mathbf{r}}$ (App.~\ref{app:equivariance}, ``Edge orientation''). Every irrep has natural parity: degree $\ell$ has parity $(-1)^\ell$ (0e, 1o, 2e, 3o), and $\rho_\ell$ is given by Eq.~\eqref{eq:o3rep}. With natural parity, $\rho_\ell(g)$ acts on degree-$\ell$ coefficients exactly as $g$ acts on the real spherical harmonics, $Y_\ell^m(\hat{\mathbf{r}}) \mapsto Y_\ell^m(g^{-1}\hat{\mathbf{r}})$, also for improper $g$, because $Y_\ell^m(-\hat{\mathbf{r}}) = (-1)^\ell\,Y_\ell^m(\hat{\mathbf{r}})$.

We show that the composed map $\mathbf{W}(\hat{\mathbf{r}})$ of Sec.~\ref{sec:translation} depends only on $\hat{\mathbf{r}}$, not on the $\mathrm{O}(3)$ aligner $A_{\hat{\mathbf{r}}}$ chosen to map $\hat{\mathbf{r}}$ to $\hat{\mathbf{z}}$. Any two aligners differ by an element of $\mathrm{Stab}(\hat{\mathbf{z}}) \cong \mathrm{O}(2)$, so it suffices to show that the per-$|m|$ weights commute with every element of this stabiliser: proper rotations $R_z(\varphi)$ and reflections through planes containing $\hat{\mathbf{z}}$.

\paragraph{Action of the stabiliser.} In the real spherical-harmonic basis, $R_z(\varphi)$ acts as the identity on every $m = 0$ component and as the $2 \times 2$ rotation
\begin{equation}
  \Omega_{|m|}(\varphi) = \begin{pmatrix} \cos|m|\varphi & -\sin|m|\varphi \\ \sin|m|\varphi & \phantom{-}\cos|m|\varphi \end{pmatrix}
\end{equation}
on the $(+|m|, -|m|)$ pair of every $(\ell, c)$ with $\ell \geq |m|$. The reflection $\sigma_v\colon (x,y,z) \mapsto (x,-y,z)$ maps $\varphi \mapsto -\varphi$, so it preserves $\cos(m\varphi)$ and negates $\sin(m\varphi)$: it acts as the identity on $m = 0$ and as $\Sigma = \mathrm{diag}(1, -1)$ on each $(+|m|, -|m|)$ pair. Every $s \in \mathrm{Stab}(\hat{\mathbf{z}})$ is either $R_z(\varphi)$ or $R_z(\varphi)\,\sigma_v$. Let $N_{|m|} = (L - |m| + 1)\,C$ be the number of $(\ell, c)$ entries at a given $|m|$. Then $\rho(s)$ is the identity on the $m = 0$ subspace and, on the $2N_{|m|}$-dimensional subspace of each $|m| > 0$, equals
\begin{equation}
  \label{eq:stab_action}
  \rho(s) = I_{N_{|m|}} \otimes S_{|m|}(s),
\end{equation}
with $S_{|m|}(s) = \Omega_{|m|}(\varphi)$ for $s = R_z(\varphi)$ and $S_{|m|}(s) = \Omega_{|m|}(\varphi)\,\Sigma$ for $s = R_z(\varphi)\,\sigma_v$. The $2 \times 2$ factor $S_{|m|}(s)$ is the same for every degree $\ell \geq |m|$ and every channel $c$. For improper $s$ this uses natural parity: an irrep of unnatural parity (\eg, 1e) would carry an extra factor $-1$ under $\sigma_v$.

\begin{proof}
Let $A$ and $A'$ be two $\mathrm{O}(3)$ elements with $A\,\hat{\mathbf{r}} = A'\,\hat{\mathbf{r}} = \hat{\mathbf{z}}$. Then $s = A' A^{-1}$ fixes $\hat{\mathbf{z}}$, so $s \in \mathrm{Stab}(\hat{\mathbf{z}})$ and $\rho(A') = \rho(s)\,\rho(A)$.

\emph{Step~1 with $A'$.} The rotated features are $\tilde{\mathbf{m}}' = \rho(s)\,\tilde{\mathbf{m}}$. By Eq.~\eqref{eq:stab_action}, the $m = 0$ components are unchanged, and each $(+|m|, -|m|)$ pair is multiplied by the same $S_{|m|}(s)$ for every $\ell \geq |m|$.

\emph{Step~2 commutes with $\rho(s)$.} On the $m = 0$ subspace, $W^{(0)}$ commutes with the identity. For $|m| > 0$, the weight acts on the $(\ell, c)$ indices and treats $+m$ and $-m$ identically, \ie, as $W^{(|m|)} \otimes I_2$. By the mixed-product property of the Kronecker product,
\begin{equation}
\begin{aligned}
  &(W^{(|m|)} \otimes I_2)\,(I_{N_{|m|}} \otimes S_{|m|}) = W^{(|m|)} \otimes S_{|m|} \\
  &\qquad = (I_{N_{|m|}} \otimes S_{|m|})\,(W^{(|m|)} \otimes I_2),
\end{aligned}
\end{equation}
so $\bar{\mathbf{m}}' = \rho(s)\,\bar{\mathbf{m}}$.

\emph{Step~3 cancels $\rho(s)$.} Since $\rho(A'^{-1}) = \rho(A^{-1})\,\rho(s)^{-1}$,
\begin{equation}
  \hat{\mathbf{m}}' = \rho(A^{-1})\,\rho(s)^{-1}\rho(s)\,\bar{\mathbf{m}} = \rho(A^{-1})\,\bar{\mathbf{m}} = \hat{\mathbf{m}}.
\end{equation}
This holds for proper and improper $s$ alike, so the composed map is independent of the choice of aligner.
\end{proof}

\section{\texorpdfstring{$\boldsymbol{\mathrm{O}(2)}$ commutant structure in the real spherical-harmonic basis}{O(2) commutant structure in the real spherical-harmonic basis}}
\label{app:commutant}

We derive the most general $\mathrm{O}(2)$-equivariant linear map in the $z$-aligned frame, working in the real spherical-harmonic basis throughout.

\paragraph{\boldmath$\mathrm{SO}(2)$ constraint.} A $z$-axis rotation $R_z(\alpha)$ acts on each $(+m, -m)$ pair as the $2 \times 2$ rotation $\Omega_{|m|}(\alpha)$ and leaves $m = 0$ unchanged. Commutation with all such rotations forces the linear map to be block-diagonal in $|m|$: components of different $|m|$ cannot mix. On the $2N_{|m|}$-dimensional subspace of each $|m| > 0$, with the components ordered as all $+|m|$ entries followed by all $-|m|$ entries, the most general $\mathrm{SO}(2)$-equivariant map has the form $\bigl(\begin{smallmatrix} P & -Q \\ Q & \phantom{-}P \end{smallmatrix}\bigr)$, where $P, Q \in \mathbb{R}^{N_{|m|} \times N_{|m|}}$ act on the $(\ell, c)$ indices (in the ordering of Eq.~\eqref{eq:stab_action}, this is $P \otimes I_2 + Q \otimes J$ with $J = \bigl(\begin{smallmatrix} 0 & -1 \\ 1 & \phantom{-}0 \end{smallmatrix}\bigr)$). The antisymmetric coupling $Q$ mixes $+m$ into $-m$ and vice versa. This is the form of the edge-frame linear layers of eSCN \citep{passaro2023reducing} and EquiformerV2 \citep{liao2023equiformerv2}, which impose only $\mathrm{SO}(3)$ equivariance and therefore constrain these layers only by the $\mathrm{SO}(2)$ subgroup that fixes the edge axis. It is also the $\mathrm{SO}(2)$ variant in our controlled comparison (Sec.~\ref{sec:ablations}): its key and value maps use these blocks for $|m| > 0$ and the same $m = 0$ block as the $\mathrm{O}(2)$ model; $Q$ is zero-initialised, so training starts from an $\mathrm{O}(2)$-equivariant map. Because $Q$ does not commute with reflections through planes containing the axis, this variant is $\mathrm{SO}(3)$- but not $\mathrm{O}(3)$-equivariant. The variant has 4,418,496 parameters, against 3,730,368 for \textsc{AtomTrick}.

\paragraph{\boldmath$\mathrm{O}(2)$ constraint.} The translation operator has the full $\mathrm{O}(2)$ symmetry, which adds the reflections through planes containing the $z$-axis. The reflection $\sigma_v\colon (x,y,z) \mapsto (x,-y,z)$ acts on each $(+|m|, -|m|)$ pair as $\Sigma = \mathrm{diag}(1, -1)$ (App.~\ref{app:well_defined}). Commutation with it forces $Q = 0$: in the ordering above, $\sigma_v$ acts as $\bigl(\begin{smallmatrix} I & 0 \\ 0 & -I \end{smallmatrix}\bigr)$, and the condition $\bigl(\begin{smallmatrix} I & 0 \\ 0 & -I \end{smallmatrix}\bigr) \bigl(\begin{smallmatrix} P & -Q \\ Q & P \end{smallmatrix}\bigr) = \bigl(\begin{smallmatrix} P & -Q \\ Q & P \end{smallmatrix}\bigr) \bigl(\begin{smallmatrix} I & 0 \\ 0 & -I \end{smallmatrix}\bigr)$ yields $Q = -Q$, hence $Q = 0$.

The result is a single real weight matrix $W^{(|m|)}$ per $|m|$ block, applied identically to the $+m$ and $-m$ components. Translation along the $z$-axis does not change the azimuthal coordinate $\varphi$, so it treats $\cos(m\varphi)$ and $\sin(m\varphi)$ identically.

\paragraph{Natural parity.} The argument requires that $\sigma_v$ act in the same way on every degree inside an $|m|$ block, which holds because every irrep has natural parity (0e, 1o, 2e, 3o; App.~\ref{app:well_defined}). If irreps of both parities were present, $\sigma_v$ would act as $\Sigma$ on the natural-parity pairs and as $-\Sigma$ on the unnatural-parity pairs (and as $-1$ on their $m = 0$ components). Commutation would then allow only the antisymmetric coupling $\bigl(\begin{smallmatrix} 0 & -Q \\ Q & \phantom{-}0 \end{smallmatrix}\bigr)$ between a natural-parity and an unnatural-parity degree, and no such coupling at $m = 0$, so a dense $W^{(|m|)} \otimes I_2$ in Eq.~\eqref{eq:per_m} would not be $\mathrm{O}(2)$-equivariant. With natural parity throughout, $W^{(|m|)} \otimes I_2$ is the general $\mathrm{O}(2)$-equivariant map. More generally, a dense $W^{(|m|)} \otimes I_2$ in Eq.~\eqref{eq:per_m} commutes with $\sigma_v$ whenever the sign $p_\ell(-1)^\ell$, with $p_\ell$ the parity of the degree-$\ell$ irrep, is the same for every degree $\ell$ in the block, because $\sigma_v$ then acts as the same $2 \times 2$ matrix on the $(+|m|, -|m|)$ pair of every degree and as the same sign on every $m = 0$ component. The released code checks this condition when the layer is constructed.

\section{\texorpdfstring{Conjugating a shared $\boldsymbol{\mathrm{O}(2)}$-equivariant map yields an $\boldsymbol{\mathrm{O}(3)}$-equivariant directional operator}{Conjugating a shared O(2)-equivariant map yields an O(3)-equivariant directional operator}}
\label{app:equivariance}

Let $\rho = \bigoplus_\ell \rho_\ell$ denote the $\mathrm{O}(3)$ representation on the full feature space. For each degree $\ell$,
\begin{equation}
  \label{eq:o3rep}
  \rho_\ell(g) = \begin{cases} D^{(\ell)}(g), & \det g = +1, \\ (-1)^\ell\, D^{(\ell)}((-I)\,g), & \det g = -1, \end{cases}
\end{equation}
where $D^{(\ell)}$ is the Wigner-$D$ matrix on $\mathrm{SO}(3)$ and $(-I)\,g \in \mathrm{SO}(3)$ when $g$ is improper. The parity factor $(-1)^\ell$ reflects $Y_\ell^m(-\hat{\mathbf{r}}) = (-1)^\ell\,Y_\ell^m(\hat{\mathbf{r}})$. We prove two results: (1) any linear operator that is $\mathrm{O}(2)$-equivariant around $\hat{\mathbf{r}}$ can be written in the canonical form of rotating to the $z$-axis, applying a $z$-axis $\mathrm{O}(2)$-equivariant map, and rotating back; (2) conjugating a fixed, shared $z$-axis $\mathrm{O}(2)$-equivariant map by direction-dependent aligners yields an $\mathrm{O}(3)$-equivariant directional operator.

\paragraph{Canonical form.} Let $\mathcal{P}\colon V \to V$ be a linear operator on an $\mathrm{O}(3)$-representation $V$ that is $\mathrm{O}(2)$-equivariant around $\hat{\mathbf{r}}$, \ie, $\rho(s)\,\mathcal{P} = \mathcal{P}\,\rho(s)$ for all $s$ in the stabiliser $\mathrm{Stab}(\hat{\mathbf{r}}) = \{g \in \mathrm{O}(3) : g\,\hat{\mathbf{r}} = \hat{\mathbf{r}}\} \cong \mathrm{O}(2)$ (rotations around $\hat{\mathbf{r}}$ and reflections through planes containing $\hat{\mathbf{r}}$). Let $\mathbf{R}$ be any rotation with $\mathbf{R}\,\hat{\mathbf{r}} = \hat{\mathbf{z}}$, and define $\mathbf{W}_z = \rho(\mathbf{R})\,\mathcal{P}\,\rho(\mathbf{R}^{-1})$. For any $s_z \in \mathrm{Stab}(\hat{\mathbf{z}})$, the element $s = \mathbf{R}^{-1} s_z \mathbf{R}$ lies in $\mathrm{Stab}(\hat{\mathbf{r}})$ and
\begin{equation}
\begin{aligned}
  \rho(s_z)\,\mathbf{W}_z &= \rho(\mathbf{R})\,\rho(s)\,\mathcal{P}\,\rho(\mathbf{R}^{-1}) \\
  &= \rho(\mathbf{R})\,\mathcal{P}\,\rho(s)\,\rho(\mathbf{R}^{-1}) = \mathbf{W}_z\,\rho(s_z),
\end{aligned}
\end{equation}
so $\mathbf{W}_z$ is $\mathrm{O}(2)$-equivariant around $\hat{\mathbf{z}}$, and $\mathcal{P} = \rho(\mathbf{R}^{-1})\,\mathbf{W}_z\,\rho(\mathbf{R})$. In particular, any direction-conditioned linear map with $\mathcal{P}(g\hat{\mathbf{r}})\,\rho(g) = \rho(g)\,\mathcal{P}(\hat{\mathbf{r}})$ for all $g \in \mathrm{O}(3)$, \eg, a CG convolution with radial weights restricted to parity-respecting paths, satisfies this condition (take $g \in \mathrm{Stab}(\hat{\mathbf{r}})$) and so has the canonical form with no antisymmetric $Q$ block (App.~\ref{app:commutant}); the $Q$ block of eSCN and EquiformerV2 arises because they impose only $\mathrm{SO}(3)$ equivariance.

\paragraph{Relation to CG convolutions.} The converse also holds for a fixed edge. In the bond frame, $Y_{\ell_f}(\hat{\mathbf{z}})$ is nonzero only at $m = 0$, so a CG convolution path $(\ell', \ell_f) \to \ell$ of $\mathbf{h}_j$ with $Y_{\ell_f}$ maps the $(\ell', m)$ component to the $(\ell, m)$ component with coefficient $C^{\ell m}_{\ell' m;\, \ell_f 0}$ (times a path weight) and preserves $|m|$ (in the complex spherical-harmonic basis; the change to the real basis mixes only the $\pm m$ components of each pair, so the conclusions below carry over). Since $C^{\ell, -m}_{\ell', -m;\, \ell_f 0} = (-1)^{\ell + \ell' + \ell_f}\, C^{\ell m}_{\ell' m;\, \ell_f 0}$, the parity-respecting paths ($\ell + \ell' + \ell_f$ even) act identically on $+m$ and $-m$, and the parity-violating paths act with opposite signs. For a pair of degrees $(\ell, \ell')$ there are $\min(\ell, \ell') + 1$ parity-respecting paths and as many blocks $|m| \le \min(\ell, \ell')$, and the matrix $\bigl(C^{\ell m}_{\ell' m;\, \ell_f 0}\bigr)_{|m|,\, \ell_f}$ is invertible (we checked all $\ell, \ell' \le 6$ numerically). Per channel pair, the path weights and the entries of $W^{(|m|)}$ therefore determine each other, so the $\mathrm{O}(2)$-equivariant maps are exactly the parity-respecting CG convolutions with filter degrees $\ell_f \le 2L$; likewise the $\min(\ell, \ell')$ parity-violating paths correspond to the $Q$ block of App.~\ref{app:commutant}. The radial gate makes the path weights of \textsc{AtomTrick} factorise as a per-$(\ell, c)$ function of $d$ times a constant.

\paragraph{The exact translation operator.} The entries of the translation operator $\mathbf{T}_{L,N}$ of Eq.~\eqref{eq:translation_linear}, for a displacement $\mathbf{r} = d\,\hat{\mathbf{r}}$, combine angular coupling (Gaunt) coefficients, which do not depend on the basis, with radial integrals that depend on $d$ and on the chosen radial functions, so the exact operator depends on the radial basis and couples degrees with distance-dependent weights; in the gated map of Eq.~\eqref{eq:gated_o2} distance enters only as a per-$(\ell, c)$ scale on the output, so it cannot represent every change-of-origin operator. Truncating the expansion at degree $L$ and $N$ radial functions and projecting back onto the truncated basis preserves the $\mathrm{O}(2)$ structure of Sec.~\ref{sec:translation} exactly, because the truncated subspace is closed under $\mathrm{Stab}(\hat{\mathbf{r}})$ and the $L^2$ projection onto it is $\mathrm{O}(2)$-equivariant.

\paragraph{\boldmath$\mathrm{O}(3)$-equivariance.} Now let $\mathcal{P}(\hat{\mathbf{r}})$ be a family of such operators parameterised by direction, with shared weights: $\mathcal{P}(\hat{\mathbf{r}}) = \rho(A_{\hat{\mathbf{r}}}^{-1})\,\mathbf{W}_z\,\rho(A_{\hat{\mathbf{r}}})$ for a fixed $\mathbf{W}_z$ and any $\mathrm{O}(3)$ element $A_{\hat{\mathbf{r}}}$ with $A_{\hat{\mathbf{r}}}\,\hat{\mathbf{r}} = \hat{\mathbf{z}}$. By App.~\ref{app:well_defined}, $\mathcal{P}(\hat{\mathbf{r}})$ depends only on $\hat{\mathbf{r}}$: if $A'_{\hat{\mathbf{r}}}$ is another aligner, then $A'_{\hat{\mathbf{r}}} A_{\hat{\mathbf{r}}}^{-1} \in \mathrm{Stab}(\hat{\mathbf{z}})$, and $\mathbf{W}_z$ commutes with this stabiliser element.

Under a global transformation $g \in \mathrm{O}(3)$, the direction transforms as $\hat{\mathbf{r}} \mapsto g\,\hat{\mathbf{r}}$. For the transformed direction, choose the aligner $A_{g\hat{\mathbf{r}}} = A_{\hat{\mathbf{r}}}\,g^{-1}$, which satisfies $A_{\hat{\mathbf{r}}}\,g^{-1}(g\,\hat{\mathbf{r}}) = \hat{\mathbf{z}}$. When $g$ is improper, $A_{\hat{\mathbf{r}}}\,g^{-1}$ may itself be improper; this is permissible because we allow $\mathrm{O}(3)$ aligners and $\mathbf{W}_z$ commutes with the full stabiliser $\mathrm{Stab}(\hat{\mathbf{z}}) \cong \mathrm{O}(2)$, including its improper elements. Then
\begin{align}
  \mathcal{P}(g\,\hat{\mathbf{r}})\,\rho(g)
  &= \rho(A_{g\hat{\mathbf{r}}}^{-1})\,\mathbf{W}_z\,\rho(A_{g\hat{\mathbf{r}}})\,\rho(g) \notag \\
  &= \rho(g\,A_{\hat{\mathbf{r}}}^{-1})\,\mathbf{W}_z\,\rho(A_{\hat{\mathbf{r}}}\,g^{-1}\,g) \notag \\
  &= \rho(g)\,\rho(A_{\hat{\mathbf{r}}}^{-1})\,\mathbf{W}_z\,\rho(A_{\hat{\mathbf{r}}}) = \rho(g)\,\mathcal{P}(\hat{\mathbf{r}}).
\end{align}
Therefore the map $(\mathbf{h},\, \hat{\mathbf{r}}) \mapsto \mathcal{P}(\hat{\mathbf{r}})\,\mathbf{h}$ is $\mathrm{O}(3)$-equivariant. Composing it with the invariant radial gate $\mathrm{diag}(\mathbf{g}(d))$ preserves this equivariance: $\mathbf{g}(d) \in \mathbb{R}^{(L+1) \times C}$ gives one scalar per $(\ell, c)$ pair, shared across all $m$-components, and depends only on the invariant distance $d$, so $\mathrm{diag}(\mathbf{g}(d))$ commutes with $\rho(g)$ for every $g \in \mathrm{O}(3)$.

\paragraph{Edge orientation.} With natural parity, Eq.~\eqref{eq:o3rep} gives $\rho_\ell(-I) = (-1)^\ell I$. If $A_{\hat{\mathbf{r}}}$ aligns $\hat{\mathbf{r}}$, then $A_{\hat{\mathbf{r}}}(-I)$ aligns $-\hat{\mathbf{r}}$, so by well-definedness $\mathcal{P}(-\hat{\mathbf{r}}) = \rho(-I)\,\mathcal{P}(\hat{\mathbf{r}})\,\rho(-I)$: the block of $\mathcal{P}(-\hat{\mathbf{r}})$ that maps degree $\ell'$ to degree $\ell$ is $(-1)^{\ell+\ell'}$ times that of $\mathcal{P}(\hat{\mathbf{r}})$. Blocks that couple degrees of opposite parity, \eg, the map from scalars into the $\ell = 1$ components, change sign when the edge is reversed. The operator is therefore not even in $\hat{\mathbf{r}}$, and the direction convention $\mathbf{r}_{ij} = \mathbf{x}_i - \mathbf{x}_j$ is part of the model definition. Equivariance holds for either convention.

\section{Architecture details}
\label{app:architecture}

\paragraph{Features.} Each atom carries $\mathbf{h}_i = \bigoplus_{\ell=0}^{L} \mathbf{h}_i^{(\ell)}$ with $\mathbf{h}_i^{(\ell)} \in \mathbb{R}^{C \times (2\ell+1)}$, $L = 3$ and $C = 64$ channels per degree, \ie, the irreps $64{\times}0\mathrm{e} \oplus 64{\times}1\mathrm{o} \oplus 64{\times}2\mathrm{e} \oplus 64{\times}3\mathrm{o}$ with $n_\text{f} = C(L+1)^2 = 1024$ components. An $\mathrm{O}(3)$-linear map applies one $C_\text{out} \times C_\text{in}$ matrix per degree, shared across $m$ \citep{thomas2018tensor}. The neighbourhood $\mathcal{N}(i)$ contains every $j \neq i$ with $d_{ij} \leq r_c = 5$\,\AA{}, without a cap on the number of neighbours; the graph cutoff and the radial cutoff are both 5\,\AA{} in every configuration, and the code refuses a model whose two cutoffs differ.

\paragraph{Embedding.} The scalar channels are initialised with a learnable embedding of the atomic number, $\mathbf{h}_i^{(0)} = \mathbf{e}_{z_i} \in \mathbb{R}^{C}$, and every $\ell > 0$ channel starts at zero. The $\ell > 0$ channels are first populated by the value path of layer~1: in the edge frame only the $m = 0$ components are non-zero, and the $|m| = 0$ block of the $\mathrm{O}(2)$-linear map sends the scalars into the $m = 0$ components of $\ell = 1, 2, 3$, which become features along $\hat{\mathbf{r}}_{ij}$ after rotating back.

\paragraph{Interaction blocks.} \textsc{AtomTrick} stacks $T = 6$ pre-norm blocks. Block $t$ updates
\begin{equation}
\begin{aligned}
  \mathbf{h}_i &\leftarrow \mathbf{h}_i + \mathrm{Attn}_t\bigl(\{\mathrm{LN}_{t,1}(\mathbf{h}_k)\}_k\bigr)_i, \\
  \mathbf{h}_i &\leftarrow \mathbf{h}_i + \mathrm{FFN}_t\bigl(\mathrm{LN}_{t,2}(\mathbf{h}_i)\bigr),
\end{aligned}
\end{equation}
with separate parameters for every block and every LayerNorm.

\paragraph{Equivariant RMS LayerNorm.} All $2T + 1 = 13$ LayerNorms (two per block and one before the readout) share one form. For $\mathbf{x} \in \mathbb{R}^{n_\text{f}}$ with components $x_{\ell,c,m}$, let $\bar{x} = \frac{1}{C}\sum_{c} x_{0,c,0}$ be the mean of the scalar channels. Then
\begin{equation}
  \label{eq:layernorm}
  \begin{aligned}
  \tilde{x}_{\ell,c,m} &= x_{\ell,c,m} - \delta_{\ell 0}\,\bar{x}, \\
  \sigma &= \Bigl(\tfrac{1}{n_\text{f}}\textstyle\sum_{\ell,c,m} \tilde{x}_{\ell,c,m}^2 + \epsilon\Bigr)^{1/2}, \\
  \mathrm{LN}(\mathbf{x})_{\ell,c,m} &= \gamma_{\ell,c}\,\tilde{x}_{\ell,c,m}/\sigma + \delta_{\ell 0}\,\beta_c,
  \end{aligned}
\end{equation}
with $\epsilon = 10^{-5}$. Only the scalar channels are centred, and a single root mean square over all degrees, channels and $m$-components ($n_\text{f} = 1024$) normalises every component; there is no per-degree balancing, so degree $\ell$ contributes $2\ell+1$ components per channel. The scale $\gamma_{\ell,c}$ is shared across $m$ (256 values) and the bias $\beta_c$ acts on $\ell = 0$ only (64 values). The map is $\mathrm{O}(3)$-equivariant because $\bar{x}$ and $\sigma$ are invariant.

\paragraph{Attention.} With $\bar{\mathbf{h}} = \mathrm{LN}_{t,1}(\mathbf{h})$, the query, keys and values are those of Eqs.~\eqref{eq:query} and~\eqref{eq:key-value} evaluated on $\bar{\mathbf{h}}$: $\mathbf{q}_i = \mathbf{W}_q \bar{\mathbf{h}}_i$, $\mathbf{k}_{ij} = \mathrm{diag}(\mathbf{g}_k(d_{ij}))\,\mathbf{W}_k(\hat{\mathbf{r}}_{ij})\,\bar{\mathbf{h}}_j$ and likewise $\mathbf{v}_{ij}$. Each degree's 64 channels are split into $H = 8$ contiguous groups of 8, so head $h$ carries $8{\times}0\mathrm{e} \oplus 8{\times}1\mathrm{o} \oplus 8{\times}2\mathrm{e} \oplus 8{\times}3\mathrm{o}$ with $d_h = 8 \cdot (1+3+5+7) = 128$ components. Following Eq.~\eqref{eq:attention},
\begin{equation}
  \alpha^h_{ij} = \frac{\langle \mathbf{q}^h_i, \mathbf{k}^h_{ij}\rangle}{\sqrt{d_h}}, \qquad
  \mathbf{o}_i = \mathbf{W}_o \bigoplus_{h=1}^{H} \sum_{j \in \mathcal{N}(i)} \alpha^h_{ij}\, \mathbf{v}^h_{ij},
\end{equation}
where $\langle\cdot,\cdot\rangle$ is the Euclidean inner product over all 128 components, which is $\mathrm{O}(3)$-invariant because the basis is orthonormal. The weights are not normalised over neighbours, can be negative, and the sum carries no degree normalisation. Attention dropout and stochastic depth are not used. $\mathbf{W}_q$ and $\mathbf{W}_o$ are bias-free $\mathrm{O}(3)$-linear maps.
One layer is pairwise at the message level, since per head $\alpha^h_{ij}\mathbf{v}^h_{ij}$ is linear in $\bar{\mathbf{h}}_i$ and quadratic in $\bar{\mathbf{h}}_j$, scaled by the gates; stacking layers builds many-body dependence, because after the first layer $\mathbf{h}_j$ already aggregates $j$'s neighbourhood.

\paragraph{\boldmath$\mathrm{O}(2)$-linear keys and values.} $\mathbf{W}_k$ and $\mathbf{W}_v$ each hold one dense matrix per $|m|$ over all $(\ell, c)$ with $\ell \geq |m|$ (Eq.~\eqref{eq:per_m}), of size $256^2$, $192^2$, $128^2$ and $64^2$ for $|m| = 0, \ldots, 3$, \ie, 122,880 weights per map, with no bias. The aligner is a proper rotation built from $\hat{\mathbf{r}}_{ij}$ and a fixed auxiliary vector $\mathbf{a}_1$, replaced by a second fixed vector $\mathbf{a}_2$ when $|\hat{\mathbf{r}}_{ij} \cdot \mathbf{a}_1| > 0.9$ so that the construction stays well conditioned. Its real Wigner-$D$ matrices are computed from ZYZ Euler angles and evaluated pole-free as $D(R) = D(RQ^\top)\,D(Q)$ for a fixed auxiliary rotation $Q$ chosen so that the Euler angles of $RQ^\top$ stay away from the poles. With this pole-free evaluation the Euler-angle parametrisation is never singular, and the forces are equivariant up to floating-point round-off for every edge direction. All reported models use this evaluation. By App.~\ref{app:well_defined}, the result does not depend on the rotation about the edge axis that this construction selects.

\paragraph{Radial gates.} Each block has one radial basis, shared by keys and values, of 32 exponential-normal functions \citep{unke2019physnet, tholke2022equivariant}
\begin{equation}
  \phi_k(d) = c(d)\,\exp\bigl(-\beta_k\,(e^{-\alpha d} - \mu_k)^2\bigr), \quad k = 1, \ldots, 32,
\end{equation}
with $\alpha = 5/r_c$, cosine cutoff $c(d) = \tfrac12\bigl(\cos(\pi d/r_c) + 1\bigr)$ for $d < r_c$ and $0$ otherwise, and learnable $\mu_k$ and $\beta_k$. The $\mu_k$ are initialised evenly spaced between $e^{-5}$ and $1$, and all $\beta_k$ to $\bigl(2(1 - e^{-5})/32\bigr)^{-2} \approx 259.5$. Keys and values have separate gate MLPs, $\mathbf{g}_k(d) = W^k_2\,\mathrm{SiLU}(W^k_1\,\boldsymbol{\phi}(d))$ and likewise $\mathbf{g}_v$, with sizes $32 \to 256 \to 256 = (L+1)C$, no biases and no output nonlinearity. The factorised gate of Eq.~\eqref{eq:gated_o2} supplies $(L+1)C = 256$ values per edge; a fully distance-dependent block $W^{(|m|)}(d_{ij})$ would instead require the radial network to output all 122,880 entries of the map per edge ($C = 64$, $L = 3$), which costs more computation and risks overfitting. The gates depend on distance only, not on the chemical elements. Since $c(r_c) = c'(r_c) = 0$, the MLPs are bias-free and $\mathrm{SiLU}(0) = 0$, every key and value vanishes with zero slope as $d_{ij} \to r_c$, so the energy is continuously differentiable when atoms cross the cutoff.

\paragraph{Feed-forward network.} With $\mathbf{x} = \mathrm{LN}_{t,2}(\mathbf{h}_i)$, a bias-free $\mathrm{O}(3)$-linear up-projection with expansion factor 4 produces $1024$ scalars, split into $\mathbf{s} \in \mathbb{R}^{4C}$ and gates $\boldsymbol{\eta} = (\boldsymbol{\eta}^{(1)}, \boldsymbol{\eta}^{(2)}, \boldsymbol{\eta}^{(3)}) \in \mathbb{R}^{3 \times 4C}$, and $\mathbf{u}^{(\ell)} \in \mathbb{R}^{4C \times (2\ell+1)}$ for $\ell = 1, 2, 3$. The gated activation \citep{weiler20183d} and a bias-free down-projection give
\begin{equation}
  \label{eq:ffn}
  \begin{gathered}
  \mathrm{FFN}(\mathbf{x})^{(0)} = W^{(0)}_\text{down}\,\mathrm{SiLU}(\mathbf{s}), \\
  \mathrm{FFN}(\mathbf{x})^{(\ell)} = W^{(\ell)}_\text{down}\bigl(\mathrm{sigmoid}(\boldsymbol{\eta}^{(\ell)}) \odot \mathbf{u}^{(\ell)}\bigr), \quad \ell \geq 1,
  \end{gathered}
\end{equation}
where each of the 768 gates multiplies all $2\ell+1$ components of one hidden channel, and $W^{(\ell)}_\text{down} \in \mathbb{R}^{C \times 4C}$.

\paragraph{Readout and forces.} A final LayerNorm precedes the readout, which uses the scalar channels only:
\begin{equation}
  \label{eq:readout}
  E_i = \mathbf{w}_3^\top\,\mathrm{SiLU}\bigl(W_2\,\mathrm{SiLU}\bigl(W_1\,\mathrm{LN}_\text{out}(\mathbf{h}_i)^{(0)}\bigr)\bigr),
\end{equation}
with sizes $64 \to 256 \to 256 \to 1$ and no biases. The energy $E = \sum_i E_i$ is the energy after subtraction of the atomic reference energies (App.~\ref{app:training}), and the forces $\mathbf{F}_i = -\partial E/\partial \mathbf{x}_i$ are computed by automatic differentiation.

\paragraph{Biases, initialisation and size.} No layer has a bias except the LayerNorm offsets $\beta_c$ on the scalar channels (13 LayerNorms with 64 offsets each); this includes $\mathbf{W}_q$, $\mathbf{W}_o$, the $\mathrm{O}(2)$-linear keys and values, the FFN, the radial MLPs and the readout. The $\mathrm{O}(3)$- and $\mathrm{O}(2)$-linear weights are initialised from $\mathcal{N}(0, 1/\text{fan-in})$, the radial MLPs and the readout with the PyTorch default for linear layers, the atom embedding from $\mathcal{N}(0, 1)$, and the LayerNorms with $\gamma = 1$, $\beta = 0$. One block has 606,912 parameters: 245,760 in the $\mathrm{O}(2)$-linear keys and values, 147,456 in the two gate MLPs, 180,224 in the FFN, 32,768 in $\mathbf{W}_q$ and $\mathbf{W}_o$, 640 in the two LayerNorms and 64 in the radial basis. With the embedding (6,400), the final LayerNorm (320) and the readout (82,176), the model has 3,730,368 parameters.

\paragraph{Ablation variants.} The variants in Table~\ref{tab:ablation} change one component each. \emph{$\mathrm{SO}(2)$} replaces the $\mathrm{O}(2)$ blocks by the $\mathrm{SO}(2)$ form of App.~\ref{app:commutant} (4,418,496 parameters). \emph{Softmax} normalises $\alpha^h_{ij}$ with a softmax over $j \in \mathcal{N}(i)$. An atom entering the cutoff has score zero but adds $e^{0}$ to the softmax denominator, which rescales the weights of the other neighbours, so the energy of this variant is not continuous at $r_c$. \emph{Per-degree LayerNorm} drops the scalar centring and divides each degree $\ell$ by $\bigl(\tfrac{1}{C}\sum_{c,m} x_{\ell,c,m}^2 + \epsilon\bigr)^{1/2}$, the root of the mean squared channel norm of that degree, with the same affine parameters. \emph{$\mathrm{O}(3)$-linear K/V} computes keys and values with node-wise $\mathrm{O}(3)$-linear maps of $\bar{\mathbf{h}}_j$ instead of the $\mathrm{O}(2)$-linear maps (2,452,416 parameters); since no other component creates $\ell > 0$ features from the scalar embedding, all $\ell > 0$ channels stay zero, and this variant is an invariant model that uses interatomic distances only. The $L_{\max}$ variants truncate the features at $\ell \leq 1$ or $\ell \leq 2$ (1,418,560 and 2,402,432 parameters), and the depth variants use $T = 4$, $8$ or $12$ blocks (2,516,544, 4,944,192 and 7,371,840 parameters).

\section{Training details}
\label{app:training}

The architecture of App.~\ref{app:architecture} is identical on rMD17, MD22 and SPICE. Training on rMD17 and MD22 uses one configuration for every molecule and system, with no per-molecule tuning (Table~\ref{tab:hparams}). SPICE differs only in batch size, number of steps, a second, energy-weighted stage with weight averaging (Table~\ref{tab:hparams}), and fitted atomic references. Every run uses AdamW \citep{loshchilov2019adamw}.

\paragraph{Loss.} For a batch of $B$ structures with $N_B$ atoms in total,
\begin{equation}
  \label{eq:loss}
  \mathcal{L} = \frac{\rho_F}{3N_B}\sum_{i=1}^{N_B}\bigl\|\hat{\mathbf{F}}_i - \mathbf{F}_i\bigr\|^2 + \frac{1-\rho_F}{B}\sum_{b=1}^{B}\bigl(\hat{E}_b - E_b\bigr)^2,
\end{equation}
with forces in eV/\AA{} and $E_b$ the energy of structure $b$ in eV after subtraction of the atomic reference energies (a per-structure energy, not per atom, on all datasets). We use $\rho_F = 0.999$, except in the second SPICE stage ($\rho_F = 0.1$).

\paragraph{Atomic reference energies and labels.} On rMD17 and MD22 we subtract a fixed per-element table ($-13.568$, $-1027.264$, $-1482.112$ and $-2038.533$\,eV for H, C, N and O). On SPICE, the per-element references are a least-squares fit $E_b \approx \sum_z N_{b,z}\,\varepsilon_z$ on the training structures. Unit conversion (kcal/mol to eV where needed) and reference subtraction are done in float64; only the residual labels are cast to fp32. The references are constant per element, so they cancel in every reported energy error.

\paragraph{Optimisation and model selection.} The learning rate warms up linearly from $10^{-8}$ times its peak value over the first 10,000 steps. Validation runs every 2,500 steps on the exponential moving average (EMA, decay 0.99, updated every step) of the weights. After warm-up, ReduceLROnPlateau acts on this validation loss with patience 3 evaluations, so the learning rate drops on the 4th consecutive non-improving check, at least 10,000 steps after the last improvement; the relative threshold is $10^{-4}$, the factor 0.8 and the minimum $10^{-7}$. Gradients are clipped to a global $\ell_2$ norm of 10. The reported model is the EMA snapshot with the lowest validation loss. Within each reported run, the test set is used only for the final evaluation of that snapshot, and every reported error is a test error.

\paragraph{SPICE.} Stage~1 trains for 900,000 steps with the rMD17 recipe at batch size 128. Stage~2 resumes from the end of stage~1; after one further step with the stage-1 settings (step 900,001), it trains steps 900,002--920,000 with $\rho_F = 0.1$, the learning rate reset to $2 \times 10^{-5}$ with a fresh plateau scheduler and no warm-up, and the EMA replaced by a uniform running average of the weights \citep{izmailov2018swa}. The reported model is this average at the stage-2 evaluation with the lowest (energy-weighted) validation loss. The recipe is the released configuration and was fixed before the reported run. Details: App.~\ref{app:spice}.

\paragraph{Precision and implementation.} Every reported \textsc{AtomTrick} model is trained and evaluated in full fp32: parameters and activations in fp32 with matrix-multiplication precision \texttt{highest}, so TF32 is not used, and labels processed in float64 as above. During training and validation, the forward pass and the force backward pass are traced into one ATen graph with \texttt{make\_fx} and compiled with \texttt{torch.compile(dynamic=True)} \citep{ansel2024pytorch2}; TorchInductor generates the Triton kernels, and there are no hand-written kernels. Test errors are computed with the uncompiled model in full fp32 and accumulated in float64; the compiled and uncompiled forces agree to a relative error of order $10^{-6}$ in the latency benchmark (randomly initialised weights; App.~\ref{app:efficiency}). Training and evaluation use PyTorch 2.5.1 (CUDA 12.1)~\citep{paszke2019pytorch,ansel2024pytorch2}, Triton 3.1.0 and Python 3.11.15; the MD simulations use OpenMM 8.5.2 (App.~\ref{app:md}). Code and configurations are described in App.~\ref{app:repro}.

\paragraph{Seeds.} rMD17 \textsc{AtomTrick} and its $\mathrm{SO}(2)$ variant are trained with three seeds (42, 1, 2) on one fixed split; the seeds change only the initialisation and the data order. We report the mean $\pm$ sample standard deviation over the three seeds ($n = 3$). All other runs (MD22, including the Ac-Ala3-NHMe model used for MD, SPICE and the remaining ablations) use seed 42 only.

\begin{table*}[t]
  \caption{Hyperparameters of \textsc{AtomTrick}. The first two blocks apply to all datasets; the third lists the settings that differ between rMD17/MD22 and SPICE. Definitions: Apps.~\ref{app:architecture} and~\ref{app:training}.}
  \label{tab:hparams}
  \centering
  \footnotesize
  \setlength{\tabcolsep}{5pt}
  \begin{tabular}{@{}lll@{}}
    \toprule
    \multicolumn{3}{@{}l}{\textbf{Model} (all datasets)} \\
    \midrule
    $L_{\max}$ & \multicolumn{2}{l}{3} \\
    Channels $C$ & \multicolumn{2}{l}{64} \\
    Blocks $T$ & \multicolumn{2}{l}{6} \\
    Heads $H$ & \multicolumn{2}{l}{8} \\
    Head size $d_h$ & \multicolumn{2}{l}{128} \\
    Radial basis & \multicolumn{2}{l}{ExpNorm} \\
    Radial basis functions & \multicolumn{2}{l}{32} \\
    Cutoff function & \multicolumn{2}{l}{cosine} \\
    Cutoff $r_c$ & \multicolumn{2}{l}{5.0\,\AA{}} \\
    Gate MLP layers & \multicolumn{2}{l}{2} \\
    Gate MLP hidden width & \multicolumn{2}{l}{256} \\
    Readout MLP layers & \multicolumn{2}{l}{3} \\
    Readout MLP hidden width & \multicolumn{2}{l}{256} \\
    MLP activation & \multicolumn{2}{l}{SiLU} \\
    \midrule
    \multicolumn{3}{@{}l}{\textbf{Optimisation} (all datasets)} \\
    \midrule
    Optimiser & \multicolumn{2}{l}{AdamW} \\
    AdamW $\beta_1$ & \multicolumn{2}{l}{0.9} \\
    AdamW $\beta_2$ & \multicolumn{2}{l}{0.999} \\
    AdamW $\epsilon$ & \multicolumn{2}{l}{$10^{-8}$} \\
    Weight decay & \multicolumn{2}{l}{0} \\
    Attention dropout & \multicolumn{2}{l}{0} \\
    Peak learning rate & \multicolumn{2}{l}{$2 \times 10^{-4}$} \\
    Warm-up & \multicolumn{2}{l}{linear} \\
    Warm-up steps & \multicolumn{2}{l}{10,000} \\
    Warm-up start factor & \multicolumn{2}{l}{$10^{-8}$} \\
    Scheduler & \multicolumn{2}{l}{ReduceLROnPlateau} \\
    Scheduler factor & \multicolumn{2}{l}{0.8} \\
    Scheduler patience & \multicolumn{2}{l}{7,500 steps} \\
    Minimum learning rate & \multicolumn{2}{l}{$10^{-7}$} \\
    Gradient clipping (global norm) & \multicolumn{2}{l}{10} \\
    Force weight $\rho_F$ (Eq.~\eqref{eq:loss}) & \multicolumn{2}{l}{0.999} \\
    Weight averaging & \multicolumn{2}{l}{EMA} \\
    EMA decay & \multicolumn{2}{l}{0.99} \\
    Validation interval & \multicolumn{2}{l}{2,500 steps} \\
    Parameter precision & \multicolumn{2}{l}{fp32} \\
    Matmul precision & \multicolumn{2}{l}{\texttt{highest}} \\
    Label precision & \multicolumn{2}{l}{float64} \\
    \midrule
    \textbf{Dataset-specific} & \textbf{rMD17, MD22} & \textbf{SPICE} \\
    \midrule
    Training steps (stage 1) & 750,000 & 900,000 \\
    Training steps (stage 2) & -- & 20,000 \\
    Batch size (train) & 4 & 128 \\
    Batch size (validation) & 4 & 128 \\
    Stage-2 learning rate & -- & $2 \times 10^{-5}$ \\
    Stage-2 force weight $\rho_F$ & -- & 0.1 \\
    Seed & 42 & 42 \\
    Seeds (rMD17 main model, $\mathrm{SO}(2)$ control) & 42, 1, 2 & -- \\
    \bottomrule
  \end{tabular}
\end{table*}

\paragraph{Compute.} Each run uses one GPU. An rMD17 run takes about 9--13\,h on an L40S (the 12-layer variant 17--19\,h), the MD22 runs 11--64\,h on an H100 or H200 depending on system size, and SPICE training about 100\,h on an H200; test evaluation takes minutes on an L40S.

\section{Datasets and splits}
\label{app:data}

\paragraph{rMD17.} We use the revised MD17 dataset \citep{christensen2020role} with its official split~1. The 1,000 training indices of split~1 are divided into 950 training and 50 validation structures, chosen with NumPy \texttt{RandomState(0)}; the test set is the official 1,000-structure test split of split~1. GotenNet \citep{aykent2025gotennet} reports the mean over the five official splits; TensorNet \citep{simeon2023tensornet} reports its two-layer model as the mean over five random 950/50 training/validation splits; we use split~1 only, with three seeds. Energies are reported in meV per structure and forces in meV/\AA{} per Cartesian component.

\paragraph{MD22.} We use the seven MD22 systems \citep{chmiela2023accurate}. The systems have 42 to 370 atoms: a peptide, a fatty acid, a tetrasaccharide, two DNA base-pair systems and two supramolecular complexes. The training-set sizes follow \citet{chmiela2023accurate}. We draw a random split with NumPy \texttt{RandomState(1)}, hold out 500 structures for validation (100 for the buckyball catcher and the nanotube), and use all remaining frames as the test set (Table~\ref{tab:md22_splits}). Units are as for rMD17.
The baselines of Table~\ref{tab:md22} use their own random splits with the same training-set sizes.

\begin{table}[t]
  \caption{MD22 splits (structures). The test set contains all frames not used for training or validation.}
  \label{tab:md22_splits}
  \centering
  \footnotesize
  \setlength{\tabcolsep}{4pt}
  \begin{tabular}{@{}lrrrr@{}}
    \toprule
    System & Atoms & Train & Val. & Test \\
    \midrule
    Ac-Ala3-NHMe & 42 & 6,000 & 500 & 78,609 \\
    DHA & 56 & 8,000 & 500 & 61,253 \\
    Stachyose & 87 & 8,000 & 500 & 18,772 \\
    AT-AT & 60 & 3,000 & 500 & 16,501 \\
    AT-AT-CG-CG & 118 & 2,000 & 500 & 7,653 \\
    Buckyball catcher & 148 & 600 & 100 & 5,402 \\
    Double-walled nanotube & 370 & 800 & 100 & 4,132 \\
    \bottomrule
  \end{tabular}
\end{table}

\paragraph{SPICE.} We use the SPICE \citep{eastman2023spice} training and test files released with MACE-OFF23 \citep{kovacs2025maceoff, moore2024maceoffdata}; the validation split and the force filter are described in App.~\ref{app:spice} (Table~\ref{tab:spice_splits}).

\begin{table}[t]
  \caption{SPICE splits (structures). Train and validation are our split of the MACE-OFF23 training file; ``Test'' is the released test file and ``Filtered'' the force-filtered copy used for every reported SPICE result.}
  \label{tab:spice_splits}
  \centering
  \footnotesize
  \setlength{\tabcolsep}{3pt}
  \begin{tabular}{@{}lrrrr@{}}
    \toprule
    Subset & Train & Val. & Test & Filtered \\
    \midrule
    PubChem & 613,899 & 32,119 & 34,093 & 33,967 \\
    DES370K Monomers & 15,984 & 877 & 889 & 889 \\
    DES370K Dimers & 249,820 & 13,244 & 13,908 & 13,908 \\
    Dipeptides & 18,741 & 1,028 & 1,025 & 1,025 \\
    Solvated amino acids & 895 & 53 & 52 & 52 \\
    Water & 1,519 & 78 & 84 & 84 \\
    QMugs & 2,597 & 151 & 144 & 144 \\
    \midrule
    Total & 903,455 & 47,550 & 50,195 & 50,069 \\
    \bottomrule
  \end{tabular}
\end{table}

%===========================================================================
% Appendix: results, efficiency, MD and reproducibility
%===========================================================================
% Supplementary results: efficiency, full benchmark tables, SPICE, MD, reproducibility.

%% ---------------------------------------------------------------------------
\section{Computational efficiency details}
\label{app:efficiency}

\paragraph{Protocol.}
All latency, throughput and memory numbers were measured on one NVIDIA H100 (80\,GB HBM3) GPU, with the models run one after another (host CPU: AMD EPYC 9454; 8 cores were allotted to the job). Every model runs in full fp32: float32 weights and inputs, matrix multiplications at precision \texttt{highest} (no TF32), and cuDNN TF32 disabled for the baselines. MACE, whose training code defaults to float64, is run with \texttt{dtype=float32}. Weights are randomly initialised, which does not affect latency. The inputs are frames $0,\dots,b{-}1$ of the raw rMD17 and MD22 trajectories for batch size $b\in\{1,4\}$, with a 5\,\AA{} cutoff, which gives 17 systems $\times$ 2 batch sizes per model. One call computes the energy and the forces $\mathbf F_i=-\partial E/\partial\mathbf x_i$ by automatic differentiation, without building a second-order graph (\texttt{create\_graph=False}) for every model. For Equiformer, whose released code builds the second-order graph, we switch this off. EquiformerV2 is built with autograd forces, and MACE runs with \texttt{training=False}. Each measurement consists of 10 warm-up calls followed by 50 timed calls, each bracketed by CUDA events. We report the median latency, the median-based throughput $b\times1000/\text{median latency}$ (structures/s), and the peak allocated GPU memory over the timed calls (\texttt{max\_memory\_allocated}, including weights) in GiB. An out-of-memory error (OOM) means more than 80\,GB was required.

\paragraph{Compilation.}
Every model is timed compiled. For \textsc{AtomTrick}, the forward pass and the force backward pass are captured into one graph per batch size with \texttt{make\_fx}, compiled with \texttt{torch.compile(dynamic=True)}~\citep{ansel2024pytorch2} (TorchInductor-generated Triton kernels; no hand-written kernels and no CUDA graphs), and executed under \texttt{torch.no\_grad()}. The graph is traced once (on ethanol) and reused for all systems through dynamic shapes; tracing takes 152\,s and 126\,s for batch sizes 1 and 4, and TorchInductor compiles the graph during the warm-up calls. The compiled and uncompiled forces agree to a relative error of $3.8\times10^{-6}$ (batch size 1) and $1.7\times10^{-6}$ (batch size 4). For the baselines, the whole energy-and-force callable is wrapped in \texttt{torch.compile(dynamic=True)} (TorchInductor, default mode, no CUDA graphs) with parameters frozen, TorchScript disabled (\texttt{PYTORCH\_JIT=0}; e3nn's TorchScript code generation off) and Dynamo never reset, so that one dynamic-shape graph per model is reused across molecules; the Dynamo trace and the Inductor compilation happen in the ten warm-up calls and are excluded from the latency (median 0.1--3.5\,s per row, at most 204\,s). Two recipes were measured per baseline: \emph{inductor}, in which Dynamo breaks the graph at \texttt{autograd.grad}, so that the energy forward is compiled and the forces come from the compiled backward (\texttt{create\_graph=False}), and \emph{fused}, in which \texttt{autograd.grad} is allowed inside the graph, so that the forward and the force backward form one compiled graph (the upstream \texttt{torch.compile} recipe of MACE, generalised; the shape of the \textsc{AtomTrick} graph). MACE compiles to a single graph; for the PyTorch Geometric models, Dynamo splits the graph at \texttt{autograd.grad}, so the inductor recipe is the faster one for them. We report the faster recipe by geometric mean over the cells where both ran: fused for MACE (fused/inductor 0.95) and inductor for GotenNet, Equiformer and EquiformerV2 (1.03, 1.24 and 1.33). After the warm-up, the energy and forces of every compiled row were checked against one uncompiled call of the same model (maximum relative error $1.2\times10^{-5}$, mostly about $10^{-6}$; a mismatch would have been recorded as a failure, never as a fallback to the uncompiled model). GotenNet runs with a small patch (one in-place \texttt{unsqueeze\_} and two boolean-mask assignments rewritten out of place) so that it compiles, and MACE is compiled in a Python 3.11 copy of its environment.

\paragraph{Models and parameter counts.}
Equiformer~\citep{liao2022equiformer}: its MD17 configuration, used for both datasets (3,496,001 parameters). EquiformerV2~\citep{liao2023equiformerv2}: the OC20 architecture N@12\_L@6\_M@2, built with autograd forces (77,182,465 parameters). GotenNet~\citep{aykent2025gotennet}: the hyperparameters of its Table~6, set up in its released code (rMD17: 12 layers and 192 channels, 21,069,057 parameters; MD22: the upper end of the listed ranges, 8 layers and 384 channels, 42,603,777 parameters). MACE~\citep{batatia2022mace}: \texttt{ScaleShiftMACE} with two interactions, hidden irreps $256{\times}0\mathrm{e}+256{\times}1\mathrm{o}+256{\times}2\mathrm{e}$, $\ell_{\max}=3$, correlation order 3 and $r_\text{max}=5$\,\AA{}, used for both datasets (3,769,616 parameters). \textsc{AtomTrick}: the final model of Sec.~\ref{sec:network} (3,730,368 parameters). Each baseline runs with its own released configuration and neighbour-list settings, in its own environment: \textsc{AtomTrick} with Python 3.11.15 and PyTorch 2.5.1 (CUDA 12.1); MACE with Python 3.11.17, PyTorch 2.5.1 (CUDA 12.1), \texttt{mace} 0.3.15 and e3nn 0.4.4; Equiformer, EquiformerV2 and GotenNet with Python 3.10, PyTorch 2.5.1 (CUDA 12.4) and PyTorch Geometric 2.7.0, with e3nn 0.5.1 for Equiformer and EquiformerV2.

\paragraph{Results.}
Tables~\ref{tab:efficiency} and~\ref{tab:efficiency_mem} give the full results. Compiled MACE, a two-interaction model, has the lowest median latency, and the gap between it and compiled \textsc{AtomTrick} closes with system size: from about 3$\times$ on rMD17 and on the MD22 systems up to 60 atoms at batch size 1 to 1.9$\times$, 1.6$\times$, 1.3$\times$ and 1.4$\times$ at 87, 118, 148 and 370 atoms, and to 1.2--1.3$\times$ on the MD22 systems at batch size 4. \textsc{AtomTrick} is faster than compiled GotenNet in 32 of the 33 cells where both ran (1.25--1.30$\times$ on rMD17, 1.02--1.79$\times$ on the MD22 systems with at least 56 atoms at batch size 1, and 1.79--2.08$\times$ on MD22 at batch size 4); the exception is the 42-atom Ac-Ala3-NHMe at batch size 1, where the two are within 6\%. GotenNet and EquiformerV2 run out of memory on the nanotube at batch size 4, the only two OOM cells among the reported rows. \textsc{AtomTrick} is faster than compiled Equiformer in all 34 cells (1.4--4.4$\times$) and than compiled EquiformerV2 in the 33 cells where it runs (7.5--13.4$\times$). At batch size 1 its latency is 13.5--14.7\,ms up to 148 atoms and 35.8\,ms for the 370-atom nanotube (MACE: 4.3--11.0\,ms and 26.3\,ms; GotenNet: 12.9--26.4\,ms and 57.8\,ms). At batch size 4 its throughput is 281--285 structures/s on rMD17 (MACE: 671--904; GotenNet: 225--227) and 32.1 structures/s on the nanotube (MACE: 41.5). Equiformer and EquiformerV2 keep a large, roughly size-independent per-call cost after compilation (57--59 and 105--106\,ms at batch size 1 on rMD17), so most of the speed difference to these two models on small systems reflects their per-call overhead rather than the interaction operator. In peak memory, \textsc{AtomTrick} is below MACE in every cell (13.67 vs.\ 25.70\,GiB on the nanotube at batch size 4) and second only to compiled Equiformer, a 3.50M-parameter model with $\ell_{\max}=2$ (8.89\,GiB in the same cell).

\begin{table*}[t]
  \caption{Median inference latency (ms) for energy and autograd forces on one H100 in full fp32, with real coordinates and randomly initialised weights; median of 50 timed calls after 10 warm-up calls. Every baseline is compiled with \texttt{torch.compile} (the faster of two recipes per model; see the text). Eqf: Equiformer; EqV2: EquiformerV2; AT: \textsc{AtomTrick}, compiled (\texttt{make\_fx} + \texttt{torch.compile}). Throughput at batch size $b$, quoted in the text, is $b\times1000/\text{latency}$ structures/s; throughputs and speed ratios in the text are computed from the unrounded medians. Rows are ordered by atom count. DW: double-walled. Parameters: Equiformer 3.50M, EquiformerV2 77.2M (autograd-force build), GotenNet 21.1M (rMD17) / 42.6M (MD22), MACE 3.77M, \textsc{AtomTrick} 3.73M. OOM: more than 80\,GB. Lowest latency per row and batch size among the compiled models in \textbf{bold}.}
  \label{tab:efficiency}
  \centering
  \footnotesize
  \setlength{\tabcolsep}{3.2pt}
  \begin{tabular}{@{}lr ccccc ccccc@{}}
    \toprule
    & & \multicolumn{5}{c}{Batch size 1} & \multicolumn{5}{c}{Batch size 4} \\
    \cmidrule(lr){3-7} \cmidrule(l){8-12}
    System & Atoms & Eqf & EqV2 & GotenNet & MACE & AT & Eqf & EqV2 & GotenNet & MACE & AT \\
    \midrule
    Ethanol & 9 & 58.3 & 105.0 & 17.6 & \textbf{4.3} & 13.5 & 58.5 & 105.9 & 17.7 & \textbf{4.4} & 14.0 \\
    Malonaldehyde & 9 & 58.9 & 104.9 & 17.6 & \textbf{4.4} & 13.6 & 58.2 & 106.1 & 17.7 & \textbf{4.4} & 14.0 \\
    Benzene & 12 & 59.0 & 105.0 & 17.1 & \textbf{4.4} & 13.5 & 58.2 & 106.1 & 17.8 & \textbf{4.5} & 14.1 \\
    Uracil & 12 & 58.7 & 104.9 & 17.2 & \textbf{4.4} & 13.5 & 57.8 & 106.0 & 17.8 & \textbf{4.5} & 14.1 \\
    Toluene & 15 & 58.6 & 104.8 & 17.2 & \textbf{4.4} & 13.6 & 58.8 & 106.7 & 17.6 & \textbf{4.5} & 14.1 \\
    Salicylic acid & 16 & 58.5 & 105.6 & 17.2 & \textbf{4.4} & 13.6 & 58.3 & 107.0 & 17.6 & \textbf{4.6} & 14.1 \\
    Naphthalene & 18 & 57.2 & 105.0 & 17.5 & \textbf{4.4} & 13.7 & 58.1 & 106.4 & 17.8 & \textbf{5.1} & 14.2 \\
    Paracetamol & 20 & 57.1 & 104.8 & 17.5 & \textbf{4.4} & 13.7 & 57.7 & 107.1 & 17.8 & \textbf{5.4} & 14.1 \\
    Aspirin & 21 & 57.3 & 105.5 & 17.6 & \textbf{4.4} & 13.7 & 58.1 & 107.8 & 17.7 & \textbf{5.7} & 14.2 \\
    Azobenzene & 24 & 57.2 & 105.8 & 17.5 & \textbf{4.4} & 13.7 & 58.0 & 107.8 & 17.8 & \textbf{6.0} & 14.1 \\
    \midrule
    Ac-Ala3-NHMe & 42 & 58.6 & 107.0 & 12.9 & \textbf{4.6} & 13.7 & 58.9 & 178.5 & 27.1 & \textbf{10.8} & 14.5 \\
    DHA & 56 & 59.0 & 108.6 & 14.0 & \textbf{5.1} & 13.8 & 58.9 & 223.3 & 34.0 & \textbf{13.7} & 16.7 \\
    AT-AT & 60 & 58.7 & 108.5 & 14.4 & \textbf{5.3} & 13.8 & 58.7 & 223.9 & 34.9 & \textbf{14.1} & 16.8 \\
    Stachyose & 87 & 58.2 & 131.0 & 18.2 & \textbf{7.4} & 14.0 & 60.4 & 361.3 & 50.4 & \textbf{22.3} & 28.2 \\
    AT-AT-CG-CG & 118 & 58.4 & 153.0 & 22.1 & \textbf{8.9} & 13.9 & 62.7 & 460.0 & 64.7 & \textbf{28.1} & 35.1 \\
    Buckyball catcher & 148 & 58.4 & 182.0 & 26.4 & \textbf{11.0} & 14.7 & 73.5 & 578.7 & 80.9 & \textbf{35.5} & 45.0 \\
    DW nanotube & 370 & 63.3 & 439.4 & 57.8 & \textbf{26.3} & 35.8 & 168.5 & OOM & OOM & \textbf{96.4} & 124.7 \\
    \bottomrule
  \end{tabular}
\end{table*}

\begin{table*}[t]
  \caption{Peak allocated GPU memory (GiB, \texttt{max\_memory\_allocated} over the timed calls, including weights) for the measurements of Table~\ref{tab:efficiency}. Column abbreviations as in Table~\ref{tab:efficiency}; every baseline column is compiled. Lowest memory per row and batch size among the compiled models in \textbf{bold} (ties at the printed precision broken on unrounded values).}
  \label{tab:efficiency_mem}
  \centering
  \footnotesize
  \setlength{\tabcolsep}{3.2pt}
  \begin{tabular}{@{}lr ccccc ccccc@{}}
    \toprule
    & & \multicolumn{5}{c}{Batch size 1} & \multicolumn{5}{c}{Batch size 4} \\
    \cmidrule(lr){3-7} \cmidrule(l){8-12}
    System & Atoms & Eqf & EqV2 & GotenNet & MACE & AT & Eqf & EqV2 & GotenNet & MACE & AT \\
    \midrule
    Ethanol & 9 & \textbf{0.06} & 0.62 & 0.46 & 0.33 & 0.26 & \textbf{0.09} & 1.18 & 1.54 & 0.50 & 0.32 \\
    Malonaldehyde & 9 & \textbf{0.06} & 0.62 & 0.47 & 0.33 & 0.26 & \textbf{0.09} & 1.18 & 1.55 & 0.50 & 0.32 \\
    Benzene & 12 & \textbf{0.06} & 0.76 & 0.73 & 0.35 & 0.28 & \textbf{0.13} & 1.69 & 2.60 & 0.63 & 0.37 \\
    Uracil & 12 & \textbf{0.06} & 0.76 & 0.74 & 0.35 & 0.28 & \textbf{0.13} & 1.68 & 2.62 & 0.63 & 0.37 \\
    Toluene & 15 & \textbf{0.07} & 0.89 & 1.02 & 0.36 & 0.29 & \textbf{0.17} & 2.23 & 3.76 & 0.77 & 0.44 \\
    Salicylic acid & 16 & \textbf{0.08} & 0.93 & 1.11 & 0.37 & 0.30 & \textbf{0.18} & 2.38 & 4.10 & 0.81 & 0.45 \\
    Naphthalene & 18 & \textbf{0.08} & 1.03 & 1.30 & 0.39 & 0.31 & \textbf{0.21} & 2.81 & 4.93 & 0.91 & 0.50 \\
    Paracetamol & 20 & \textbf{0.09} & 1.09 & 1.44 & 0.41 & 0.31 & \textbf{0.22} & 3.01 & 5.33 & 0.98 & 0.52 \\
    Aspirin & 21 & \textbf{0.09} & 1.16 & 1.59 & 0.42 & 0.32 & \textbf{0.24} & 3.23 & 5.74 & 1.04 & 0.54 \\
    Azobenzene & 24 & \textbf{0.10} & 1.20 & 1.68 & 0.44 & 0.33 & \textbf{0.26} & 3.48 & 6.34 & 1.13 & 0.57 \\
    \midrule
    Ac-Ala3-NHMe & 42 & \textbf{0.22} & 2.81 & 3.91 & 0.75 & 0.50 & \textbf{0.73} & 9.88 & 14.84 & 2.44 & 1.27 \\
    DHA & 56 & \textbf{0.28} & 3.65 & 5.06 & 0.94 & 0.60 & \textbf{0.97} & 13.31 & 19.71 & 3.22 & 1.65 \\
    AT-AT & 60 & \textbf{0.28} & 3.67 & 5.24 & 0.97 & 0.60 & \textbf{0.97} & 13.37 & 20.48 & 3.32 & 1.65 \\
    Stachyose & 87 & \textbf{0.48} & 6.35 & 8.54 & 1.48 & 0.89 & \textbf{1.73} & 23.99 & 33.57 & 5.43 & 2.82 \\
    AT-AT-CG-CG & 118 & \textbf{0.59} & 8.05 & 11.04 & 1.89 & 1.08 & \textbf{2.21} & 30.83 & 43.48 & 7.05 & 3.56 \\
    Buckyball catcher & 148 & \textbf{0.76} & 10.33 & 14.39 & 2.37 & 1.34 & \textbf{2.89} & 40.01 & 56.87 & 9.02 & 4.56 \\
    DW nanotube & 370 & \textbf{2.27} & 29.43 & 37.86 & 6.45 & 3.61 & \textbf{8.89} & OOM & OOM & 25.70 & 13.67 \\
    \bottomrule
  \end{tabular}
\end{table*}

%% ---------------------------------------------------------------------------
\section{Full benchmark results}
\label{app:full_results}

All \textsc{AtomTrick} numbers in this section are test errors of models trained and evaluated in full fp32 with float64 labels (App.~\ref{app:training}). Checkpoints were selected by validation loss. All metrics are pooled over the test set: the force MAE averages $|\Delta F|$ over all atoms and the three Cartesian components, and $F_{L2}=\frac{1}{N_\text{at}}\sum_i\|\hat{\mathbf F}_i-\mathbf F_i\|_2$ averages the per-atom error-vector norm.

\paragraph{rMD17.}
Table~\ref{tab:rmd17_full} gives, for each molecule, the mean and sample standard deviation over seeds 42, 1 and 2 of the energy and force MAE, $F_{L2}$, and the energy and force RMSE of \textsc{AtomTrick}, together with the energy and force MAE of the $\mathrm{SO}(2)$ control of Sec.~\ref{sec:ablations}, trained with the same three seeds. The baselines' energy and force MAEs are in Table~\ref{tab:rmd17}. Tables~\ref{tab:ablation_full} and~\ref{tab:ablation_full_f} break down the energy and force MAE of all single-seed ablations of Table~\ref{tab:ablation} by molecule, next to the seed-42 full model that they are compared with.
\paragraph{rMD17 comparison with the baselines.}
At the printed precision of Table~\ref{tab:rmd17}, \textsc{AtomTrick} has the lowest force MAE on eight of ten molecules and the joint-lowest on benzene, with Allegro and GotenNet on uracil (1.8 vs.\ 2.1\,meV/\AA{}); its force MAE is below that of NequIP, BOTNet and TensorNet on all ten molecules and at or below MACE's on all ten. The molecule-averaged comparison with GotenNet in Sec.~\ref{sec:rmd17} uses the averages of its published per-molecule values (2.47\,meV/\AA{} and 0.51\,meV), not rounded to the precision of Table~\ref{tab:rmd17}. On these values, the force MAE of \textsc{AtomTrick} ($2.23\pm0.02$\,meV/\AA{}) is lower than GotenNet's on eight molecules, for every seed, and its energy MAE ($0.45\pm0.01$\,meV) is lower on the same eight; benzene and uracil are the two exceptions for both quantities. These figures compare our split~1 with GotenNet's five-split mean. The energy margins are smaller than the force margins, as expected from a loss that weights forces heavily ($\rho_F=0.999$ on the force term and $1-\rho_F$ on the energy term; Eq.~\eqref{eq:loss}).

\paragraph{\boldmath$\mathrm{O}(2)$ versus $\mathrm{SO}(2)$.} The $\mathrm{SO}(2)$ control replaces each per-$|m|$ key and value block by the general $\mathrm{SO}(2)$-equivariant form, whose antisymmetric $\pm m$ coupling does not commute with reflections (App.~\ref{app:commutant}); the added block is initialised to zero, so training starts from an $\mathrm{O}(2)$-equivariant model. In the three-seed comparison of Table~\ref{tab:ablation}, the control has a 41.8\% higher force MAE (3.159 vs.\ 2.227\,meV/\AA{}; equivalently, the $\mathrm{O}(2)$ model is 29.5\% lower) and a 48.7\% higher energy MAE (0.666 vs.\ 0.448\,meV). It is worse on all ten molecules for both quantities (two-sided sign test, $p=0.002$) and in all 30 seed-paired comparisons, with per-molecule force gaps from 18\% (benzene) to 49\% (ethanol; Table~\ref{tab:rmd17_full}).

\paragraph{Single-seed ablations.} The $\mathrm{O}(3)$-linear variant is worse than the seed-42 full model on all ten molecules for both quantities (Tables~\ref{tab:ablation_full} and~\ref{tab:ablation_full_f}). The 8- and 12-layer models lower the force MAE on all ten molecules and the energy MAE on nine and on all ten molecules, respectively. The softmax variant, whose energy is discontinuous when an atom crosses $r_c$ (App.~\ref{app:architecture}), has a much larger energy error.

\paragraph{Seed-to-seed variation.} The sample standard deviation of the full model over three seeds is 2.9\% of its molecule-averaged energy MAE and 1.0\% of its force MAE (Table~\ref{tab:ablation}). A difference between two single-seed runs varies by about $\sqrt{2}$ times these values, so single-seed changes below roughly twice that (8\% for energy, 3\% for force) are within seed-to-seed variation; this applies to the energy changes for $L_{\max}=2$ and for four and eight layers, whereas every force change in Table~\ref{tab:ablation} is larger.
\begin{table*}[t]
  \caption{Per-molecule rMD17 test errors (1{,}000 test structures of split~1): mean $\pm$ sample standard deviation over seeds 42, 1 and 2. $E$ in meV (total energy per structure), $F$ and $F_{L2}$ in meV/\AA{}. The $\mathrm{SO}(2)$ columns are the $\mathrm{SO}(2)$ K/V control (4.42M parameters vs.\ 3.73M), with the same seeds. In the ``Mean'' row the value is the mean over the three per-seed molecule averages and the $\pm$ is their sample standard deviation; ${<}0.001$: below the printed precision.}
  \label{tab:rmd17_full}
  \centering
  \footnotesize
  \setlength{\tabcolsep}{4pt}
  \begin{tabular}{@{}l ccccc cc@{}}
    \toprule
    & \multicolumn{5}{c}{\textsc{AtomTrick} ($\mathrm{O}(2)$ K/V)} & \multicolumn{2}{c}{$\mathrm{SO}(2)$ K/V control} \\
    \cmidrule(lr){2-6} \cmidrule(l){7-8}
    Molecule & $E$ MAE & $F$ MAE & $F_{L2}$ & $E$ RMSE & $F$ RMSE & $E$ MAE & $F$ MAE \\
    \midrule
    Aspirin & $1.394\pm0.093$ & $4.913\pm0.077$ & $9.844\pm0.149$ & $2.259\pm0.048$ & $8.192\pm0.058$ & $2.053\pm0.050$ & $6.886\pm0.067$ \\
    Azobenzene & $0.429\pm0.005$ & $1.839\pm0.013$ & $3.685\pm0.026$ & $0.609\pm0.016$ & $3.038\pm0.044$ & $0.601\pm0.039$ & $2.544\pm0.048$ \\
    Benzene & $0.029\pm0.007$ & $0.238\pm0.018$ & $0.478\pm0.037$ & $0.039\pm0.008$ & $0.398\pm0.033$ & $0.047\pm0.006$ & $0.281\pm0.022$ \\
    Ethanol & $0.280\pm0.016$ & $1.911\pm0.040$ & $3.847\pm0.089$ & $0.515\pm0.049$ & $4.399\pm0.399$ & $0.437\pm0.018$ & $2.853\pm0.133$ \\
    Malonaldehyde & $0.469\pm0.014$ & $3.329\pm0.070$ & $6.658\pm0.138$ & $0.747\pm0.042$ & $5.785\pm0.124$ & $0.723\pm0.028$ & $4.870\pm0.098$ \\
    Naphthalene & $0.150\pm0.005$ & $0.779\pm0.012$ & $1.571\pm0.028$ & $0.206\pm0.010$ & $1.208\pm0.027$ & $0.187\pm0.011$ & $1.044\pm0.006$ \\
    Paracetamol & $0.793\pm0.016$ & $3.501\pm0.102$ & $7.024\pm0.208$ & $1.130\pm0.025$ & $5.727\pm0.241$ & $1.211\pm0.022$ & $4.932\pm0.176$ \\
    Salicylic acid & $0.483\pm0.006$ & $2.708\pm0.063$ & $5.496\pm0.119$ & $0.832\pm0.093$ & $5.307\pm0.206$ & $0.704\pm0.011$ & $3.855\pm0.105$ \\
    Toluene & $0.151\pm{<}0.001$ & $0.920\pm0.010$ & $1.844\pm0.019$ & $0.222\pm0.007$ & $1.477\pm0.050$ & $0.226\pm0.006$ & $1.290\pm0.017$ \\
    Uracil & $0.298\pm0.009$ & $2.131\pm0.015$ & $4.345\pm0.037$ & $0.491\pm0.031$ & $3.722\pm0.057$ & $0.467\pm0.019$ & $3.033\pm0.013$ \\
    \midrule
    Mean & $0.448\pm0.013$ & $2.227\pm0.023$ & $4.479\pm0.044$ & $0.705\pm0.010$ & $3.925\pm0.024$ & $0.666\pm0.005$ & $3.159\pm0.013$ \\
    \bottomrule
  \end{tabular}
\end{table*}

\begin{table*}[t]
  \caption{Per-molecule rMD17 test energy MAE (meV) of the single-run ablations (Table~\ref{tab:ablation}) and of the single-run full model they are compared with. Force MAE: Table~\ref{tab:ablation_full_f}.}
  \label{tab:ablation_full}
  \centering
  \footnotesize
  \setlength{\tabcolsep}{4pt}
  \begin{tabular}{@{}l ccccccccc@{}}
    \toprule
    Molecule & Full & Softmax & Per-deg.\ LN & $\mathrm{O}(3)$ K/V & $L_{\max}{=}2$ & $L_{\max}{=}1$ & 4 layers & 8 layers & 12 layers \\
    \midrule
    Aspirin & 1.481 & 2.189 & 1.590 & 22.498 & 1.406 & 2.128 & 1.408 & 1.323 & 1.271 \\
    Azobenzene & 0.427 & 1.317 & 0.543 & 21.621 & 0.491 & 0.657 & 0.502 & 0.429 & 0.394 \\
    Benzene & 0.037 & 0.040 & 0.030 & 0.999 & 0.023 & 0.031 & 0.031 & 0.034 & 0.036 \\
    Ethanol & 0.295 & 0.285 & 0.309 & 1.391 & 0.309 & 0.507 & 0.311 & 0.262 & 0.282 \\
    Malonaldehyde & 0.453 & 0.513 & 0.556 & 3.415 & 0.570 & 0.776 & 0.484 & 0.444 & 0.445 \\
    Naphthalene & 0.152 & 0.830 & 0.171 & 10.424 & 0.146 & 0.245 & 0.153 & 0.134 & 0.125 \\
    Paracetamol & 0.792 & 1.648 & 0.969 & 14.218 & 0.843 & 1.150 & 0.815 & 0.770 & 0.744 \\
    Salicylic acid & 0.478 & 2.586 & 0.504 & 10.878 & 0.508 & 0.644 & 0.526 & 0.442 & 0.450 \\
    Toluene & 0.151 & 1.252 & 0.182 & 5.306 & 0.166 & 0.239 & 0.172 & 0.144 & 0.142 \\
    Uracil & 0.301 & 0.710 & 0.303 & 3.924 & 0.308 & 0.423 & 0.304 & 0.279 & 0.259 \\
    \midrule
    Mean & 0.457 & 1.137 & 0.516 & 9.467 & 0.477 & 0.680 & 0.471 & 0.426 & 0.415 \\
    \bottomrule
  \end{tabular}
\end{table*}

\begin{table*}[t]
  \caption{Per-molecule rMD17 test force MAE (meV/\AA{}) of the single-run ablations (Table~\ref{tab:ablation}) and of the single-run full model they are compared with.}
  \label{tab:ablation_full_f}
  \centering
  \footnotesize
  \setlength{\tabcolsep}{4pt}
  \begin{tabular}{@{}l ccccccccc@{}}
    \toprule
    Molecule & Full & Softmax & Per-deg.\ LN & $\mathrm{O}(3)$ K/V & $L_{\max}{=}2$ & $L_{\max}{=}1$ & 4 layers & 8 layers & 12 layers \\
    \midrule
    Aspirin & 4.930 & 5.041 & 5.712 & 31.993 & 5.090 & 7.139 & 5.114 & 4.767 & 4.691 \\
    Azobenzene & 1.824 & 2.085 & 2.147 & 27.327 & 2.089 & 2.739 & 2.016 & 1.813 & 1.672 \\
    Benzene & 0.257 & 0.316 & 0.271 & 5.114 & 0.227 & 0.260 & 0.248 & 0.218 & 0.203 \\
    Ethanol & 1.951 & 1.980 & 2.111 & 8.862 & 2.009 & 3.130 & 2.140 & 1.788 & 1.807 \\
    Malonaldehyde & 3.249 & 3.457 & 4.049 & 19.207 & 3.952 & 5.186 & 3.429 & 3.123 & 3.064 \\
    Naphthalene & 0.777 & 1.012 & 0.937 & 16.183 & 0.881 & 1.298 & 0.881 & 0.753 & 0.746 \\
    Paracetamol & 3.467 & 3.765 & 4.164 & 27.937 & 3.753 & 5.034 & 3.678 & 3.314 & 3.291 \\
    Salicylic acid & 2.732 & 3.170 & 2.905 & 23.801 & 2.934 & 3.634 & 2.836 & 2.587 & 2.571 \\
    Toluene & 0.928 & 1.087 & 1.130 & 16.733 & 1.021 & 1.463 & 1.005 & 0.895 & 0.876 \\
    Uracil & 2.122 & 2.420 & 2.209 & 15.837 & 2.231 & 2.822 & 2.200 & 1.950 & 1.881 \\
    \midrule
    Mean & 2.224 & 2.433 & 2.564 & 19.299 & 2.419 & 3.270 & 2.355 & 2.121 & 2.080 \\
    \bottomrule
  \end{tabular}
\end{table*}

\paragraph{MD22.}
Table~\ref{tab:md22_full} gives the energy and force MAE on MD22 (single seed, 42) with all baselines, which are printed to two decimals after conversion from the kcal/mol values of \citet{aykent2025gotennet} (Table~3), except MACE on the buckyball catcher and the nanotube, which is from Table~I of \citet{kovacs2023evaluation}. \citet{li2024lsrm} first reported the Allegro and Equiformer values. In energy MAE, \textsc{AtomTrick} is below sGDML, Allegro, Equiformer and ViSNet on all seven systems, below MACE on six (Ac-Ala3-NHMe is the exception) and below GotenNet-B on AT-AT-CG-CG; GotenNet-B has the lowest energy MAE on the other six systems.
In force MAE, \textsc{AtomTrick} is 14\%, 12\% and 33\% lower than GotenNet-B on Ac-Ala3-NHMe, AT-AT-CG-CG and the buckyball catcher, within 2.5\% on DHA and AT-AT, and within 7\% on stachyose and the double-walled nanotube, where GotenNet-B is lower; differences of a few percent are comparable to run-to-run and split-to-split variation.

\begin{table*}[t]
  \caption{MD22 test MAE: energy ($E$, meV, total energy per structure) and forces ($F$, meV/\AA{}). \textsc{AtomTrick}: test set = all frames not used for training or validation. Baselines from Table~3 of \citet{aykent2025gotennet}, converted from kcal/mol (1\,kcal/mol $=$ 43.364\,meV) and printed to two decimals; $^\dagger$not listed there, MACE on the buckyball catcher and DW nanotube from Table~I of \citet{kovacs2023evaluation} ($F$ given there to one decimal; $E$ converted from meV/atom by multiplying by the atom count). DW: double-walled. Best value per row in \textbf{bold}.}
  \label{tab:md22_full}
  \centering
  \footnotesize
  \setlength{\tabcolsep}{4pt}
  \begin{tabular}{@{}llr ccccccc@{}}
    \toprule
    System & & Atoms & sGDML & Allegro & MACE & Equiformer & ViSNet & GotenNet-B & \textsc{AtomTrick} \\
    \midrule
    \multirow{2}{*}{Ac-Ala3-NHMe}
      & $E$ & \multirow{2}{*}{42}  & 16.92 & 4.42 & 2.69 & 3.59 & 3.45 & \textbf{2.19} & 2.98 \\
      & $F$ &                      & 34.55 & 4.63 & 3.80 & 3.49 & 4.21 & 2.46 & \textbf{2.11} \\[2pt]
    \multirow{2}{*}{DHA}
      & $E$ & \multirow{2}{*}{56}  & 56.88 & 5.00 & 5.71 & 7.75 & 6.62 & \textbf{2.49} & 4.95 \\
      & $F$ &                      & 32.41 & 3.17 & 2.80 & 2.19 & 2.90 & 1.83 & \textbf{1.81} \\[2pt]
    \multirow{2}{*}{Stachyose}
      & $E$ & \multirow{2}{*}{87}  & 175.61 & 10.78 & 5.39 & 6.09 & 5.56 & \textbf{2.92} & 4.91 \\
      & $F$ &                      & 29.24 & 4.21 & 3.80 & 2.75 & 3.77 & \textbf{1.85} & 1.96 \\[2pt]
    \multirow{2}{*}{AT-AT}
      & $E$ & \multirow{2}{*}{60}  & 31.37 & 6.19 & 4.74 & 5.68 & 7.32 & \textbf{2.36} & 3.19 \\
      & $F$ &                      & 29.97 & 4.13 & 4.30 & 4.16 & 4.64 & \textbf{2.07} & 2.12 \\[2pt]
    \multirow{2}{*}{AT-AT-CG-CG}
      & $E$ & \multirow{2}{*}{118} & 60.21 & 17.06 & 6.84 & 6.55 & 8.65 & 4.00 & \textbf{3.81} \\
      & $F$ &                      & 30.48 & 5.55 & 5.00 & 5.43 & 6.78 & 3.23 & \textbf{2.83} \\[2pt]
    \multirow{2}{*}{Buckyball catcher}
      & $E$ & \multirow{2}{*}{148} & 51.87 & 22.80 & 20.87$^\dagger$ & 17.25 & 19.17 & \textbf{13.15} & 14.49 \\
      & $F$ &                      & 29.57 & 3.85 & 3.7$^\dagger$ & 4.83 & 5.79 & 3.42 & \textbf{2.30} \\[2pt]
    \multirow{2}{*}{DW nanotube}
      & $E$ & \multirow{2}{*}{370} & 173.99 & 95.82 & 71.78$^\dagger$ & 51.80 & 44.83 & \textbf{28.80} & 32.78 \\
      & $F$ &                      & 22.68 & 14.87 & 12.0$^\dagger$ & 11.91 & 17.17 & \textbf{8.19} & 8.78 \\
    \bottomrule
  \end{tabular}
\end{table*}

\paragraph{\boldmath Force MAE and $F_{L2}$.}
Table~\ref{tab:fl2} lists the force MAE and $F_{L2}$ of \textsc{AtomTrick} on both benchmarks. The ratio $F_{L2}/F_\text{MAE}$ is 2.00--2.04 on rMD17 and 2.00--2.01 on MD22. This is close to 2, the value for any isotropic error distribution: if the direction of $\mathbf e$ is uniform on the sphere and independent of its norm, then $\mathbb E|e_x|=\tfrac12\,\mathbb E\|\mathbf e\|_2$ (\eg, for an isotropic Gaussian, $\mathbb E|e_x|=\sigma\sqrt{2/\pi}$ and $\mathbb E\|\mathbf e\|_2=2\sigma\sqrt{2/\pi}$). The ratio is thus consistent with nearly isotropic force errors, and the two metrics order the systems identically for \textsc{AtomTrick} on both benchmarks. Published baselines report the force MAE, which is therefore the metric of the comparison tables.

\begin{table*}[t]
  \caption{Force MAE vs.\ mean per-atom L2 force error $F_{L2}$ (meV/\AA{}) of \textsc{AtomTrick}. rMD17: mean over seeds 42, 1 and 2 (standard deviations in Table~\ref{tab:rmd17_full}); MD22: single run.}
  \label{tab:fl2}
  \centering
  \footnotesize
  \setlength{\tabcolsep}{4.5pt}
  \begin{tabular}{@{}l ccccccccccc@{}}
    \toprule
    rMD17 & Asp. & Azo. & Ben. & Eth. & Mal. & Nap. & Par. & Sal. & Tol. & Ura. & Mean \\
    \midrule
    $F_\text{MAE}$ & 4.91 & 1.84 & 0.24 & 1.91 & 3.33 & 0.78 & 3.50 & 2.71 & 0.92 & 2.13 & 2.23 \\
    $F_{L2}$       & 9.84 & 3.69 & 0.48 & 3.85 & 6.66 & 1.57 & 7.02 & 5.50 & 1.84 & 4.35 & 4.48 \\
    \midrule
    MD22 & \multicolumn{2}{c}{Ac-Ala3-NHMe} & DHA & \multicolumn{2}{c}{Stachyose} & AT-AT & \multicolumn{2}{c}{AT-AT-CG-CG} & \multicolumn{2}{c}{Buckyball} & Nanotube \\
    \midrule
    $F_\text{MAE}$ & \multicolumn{2}{c}{2.11} & 1.81 & \multicolumn{2}{c}{1.96} & 2.12 & \multicolumn{2}{c}{2.83} & \multicolumn{2}{c}{2.30} & 8.78 \\
    $F_{L2}$       & \multicolumn{2}{c}{4.22} & 3.63 & \multicolumn{2}{c}{3.92} & 4.24 & \multicolumn{2}{c}{5.67} & \multicolumn{2}{c}{4.60} & 17.61 \\
    \bottomrule
  \end{tabular}
\end{table*}

%% ---------------------------------------------------------------------------
\section{SPICE details}
\label{app:spice}

\paragraph{Data.}
We use the SPICE~\citep{eastman2023spice} train/test files released with MACE-OFF23~\citep{kovacs2025maceoff,moore2024maceoffdata}: \texttt{train\_\allowbreak large\_\allowbreak neut\_\allowbreak no\_\allowbreak bad\_\allowbreak clean} (951{,}005 structures) and \texttt{test\_\allowbreak large\_\allowbreak neut\_\allowbreak all} (50{,}195 structures). They contain neutral molecules with the elements H, C, N, O, F, P, S, Cl, Br and I, labelled at the $\omega$B97M-D3(BJ)/def2-TZVPPD level. We use the DFT energies and forces and ignore the MACE predictions stored in the same files. A random 5\% of the training structures (seed 42) is held out for validation, leaving 903{,}455 for training and 47{,}550 for validation. The split is made at the structure level. We do not re-split the released test file; the only change we make to it is the force filter described below, which removes structures. The released test file contains seven test subsets of MACE-OFF23 (SI Table~S1). In the released files, no test frame is identical to a training frame; most test structures with a SMILES string (all but 228 of the 50{,}195) share it with at least one training structure as a different conformer, so the test set measures generalisation to new conformations.

\paragraph{Force filter.}
All reported SPICE results use a force-filtered copy of the test file. A structure is kept only if, in its DFT labels, the largest per-atom force norm is at most 15\,eV/\AA{} and the norm of the net force is at most 0.1\,eV/\AA{}. Both quantities are computed in float64 from the labels only, never from model predictions. These are the thresholds that MACE-OFF applies when cleaning its SPICE~2 training data; we apply them to the released test file. The filter removes 126 structures, all from PubChem (121 by the maximum-force criterion, with per-atom DFT forces of up to 55.6\,eV/\AA{}, and 5 by the net-force criterion), and leaves 50{,}069 structures. The other six subsets are unchanged. The test counts in Table~1 of \citet{kovacs2025maceoff} agree with the released file for five subsets and differ slightly for PubChem (33{,}884 vs.\ 34{,}093) and DES370K Dimers (13{,}896 vs.\ 13{,}908). The MACE-OFF23 errors in Tables~\ref{tab:spice} and~\ref{tab:spice_full} are its published values \citep[SI Table~S1]{kovacs2025maceoff}.

\paragraph{Metrics.}
As in MACE-OFF23, the energy error of a structure is divided by its number of atoms, and MAE and RMSE are taken over structures (meV/atom); force errors are per Cartesian component, pooled over all atoms of the evaluated set (meV/\AA{}). The ``All (pooled)'' row pools the 50{,}069 structures and has no MACE-OFF23 counterpart. Per-element reference energies are fitted by least squares on the training structures, in float64. They are subtracted from the labels for training and added back for prediction, so they do not affect the errors.

\paragraph{Training and model selection.}
The architecture is the final model with 3,730,368 parameters (Sec.~\ref{sec:network}). The two-stage schedule (900{,}000 steps at $\rho_F=0.999$, then a stage-2 job whose first step, 900{,}001, still uses the stage-1 settings and whose steps 900{,}002--920{,}000 use $\rho_F=0.1$ with a uniform weight average~\citep{izmailov2018swa}) is given in App.~\ref{app:training} and Table~\ref{tab:hparams}. The reported model is the stage-2 weight average with the lowest validation loss, at step 907{,}500. The validation loss uses $\rho_F=0.1$ in this stage. The test set is not used to select the checkpoint, and one checkpoint is used for all subsets. Training uses one NVIDIA H200 (99.9\,h for stage~1 and 2.4\,h for stage~2); test evaluation runs on one L40S, uncompiled, in full fp32.

\begin{table*}[t]
  \caption{SPICE test errors on the force-filtered test set (50{,}069 structures; see text). $E$: meV/atom; $F$: meV/\AA{}. MACE-OFF23-S/M/L: published values from SI Table~S1 of \citet{kovacs2025maceoff}. AT: \textsc{AtomTrick}. $N$: test structures in the filtered file.}
  \label{tab:spice_full}
  \centering
  \scriptsize
  \setlength{\tabcolsep}{3pt}
  \begin{tabular}{@{}lr cccc cccc cccc cccc@{}}
    \toprule
    & & \multicolumn{4}{c}{$E$ MAE} & \multicolumn{4}{c}{$E$ RMSE} & \multicolumn{4}{c}{$F$ MAE} & \multicolumn{4}{c}{$F$ RMSE} \\
    \cmidrule(lr){3-6} \cmidrule(lr){7-10} \cmidrule(lr){11-14} \cmidrule(l){15-18}
    Subset & $N$ & S & M & L & AT & S & M & L & AT & S & M & L & AT & S & M & L & AT \\
    \midrule
    PubChem              & 33{,}967 & 1.41 & 0.91 & 0.88 & 0.37 & 2.74 & 2.02 & 2.48 & 1.43 & 35.68 & 20.57 & 14.75 & 7.99 & 61.83 & 40.51 & 33.34 & 24.82 \\
    DES370K Monomers     & 889      & 1.04 & 0.63 & 0.59 & 0.26 & 1.47 & 0.90 & 0.84 & 0.40 & 17.63 & 9.36  & 6.58  & 3.98 & 26.15 & 14.31 & 10.27 & 6.02 \\
    DES370K Dimers       & 13{,}908 & 0.98 & 0.58 & 0.54 & 0.35 & 1.51 & 0.91 & 0.87 & 0.59 & 16.31 & 9.02  & 6.62  & 4.62 & 28.48 & 16.81 & 12.81 & 7.77 \\
    Dipeptides           & 1{,}025  & 0.84 & 0.52 & 0.42 & 0.20 & 1.26 & 0.85 & 0.70 & 0.29 & 25.07 & 14.27 & 10.19 & 6.14 & 36.97 & 22.25 & 16.19 & 9.82 \\
    Solvated amino acids & 52       & 1.60 & 1.21 & 0.98 & 0.47 & 1.98 & 1.55 & 1.32 & 0.58 & 38.56 & 23.26 & 19.43 & 14.94 & 53.55 & 32.19 & 26.91 & 19.73 \\
    Water                & 84       & 1.67 & 0.76 & 0.83 & 0.51 & 2.07 & 0.99 & 0.99 & 0.65 & 28.53 & 15.27 & 13.57 & 10.74 & 39.33 & 21.40 & 18.78 & 14.14 \\
    QMugs                & 144      & 1.03 & 0.69 & 0.45 & 0.23 & 1.28 & 0.89 & 0.58 & 0.31 & 41.45 & 23.58 & 16.93 & 8.73 & 62.46 & 36.73 & 27.17 & 13.26 \\
    \midrule
    All (pooled)         & 50{,}069 & -- & -- & -- & 0.36 & -- & -- & -- & 1.22 & -- & -- & -- & 7.44 & -- & -- & -- & 22.61 \\
    \bottomrule
  \end{tabular}
\end{table*}

\paragraph{Comparison with MACE-OFF23.} Rounded to the two decimals of SI Table~S1, \textsc{AtomTrick} is lower than each of MACE-OFF23-S, \mbox{-M} and~\mbox{-L} in all 28 subset $\times$ metric cells of Table~\ref{tab:spice_full}, with no ties. Relative to MACE-OFF23-L, its energy MAE is 36--58\% lower and its force MAE 21--48\% lower per subset (margins computed from the unrounded \textsc{AtomTrick} values). The pooled force $F_{L2}$ (mean over atoms of $\|\Delta\mathbf{F}_i\|_2$) is 14.88\,meV/\AA{}.

%% ---------------------------------------------------------------------------
\section{Molecular dynamics details}
\label{app:md}

\begin{figure}[t]
  \centering
  \includegraphics[width=\linewidth]{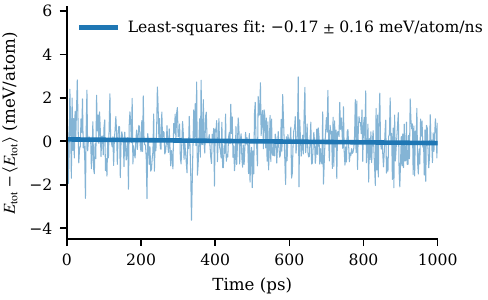}\\[2pt]
  \includegraphics[width=\linewidth]{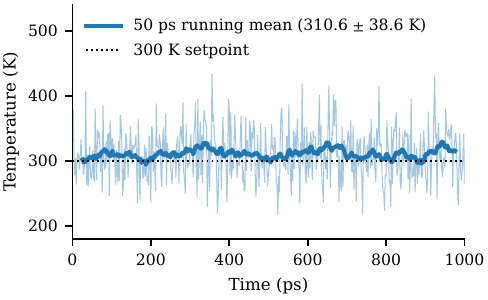}
  \caption{1\,ns MD of Ac-Ala3-NHMe. Top: NVE total energy per atom relative to its mean over the run, with its least-squares fit (slope $\pm$ standard error in the legend). Bottom: NVT temperature (thin: 2\,ps frames; thick: running mean; mean $\pm$ standard deviation $\sigma_T$ in the legend) with the 300\,K setpoint.}
  \label{fig:md_nve}
\end{figure}

\paragraph{Protocol.}
We simulate Ac-Ala3-NHMe (42 atoms, gas phase, no periodic boundary conditions), starting from frame~0 of the MD22 test split at 300\,K with a 1\,fs time step. Integration uses an OpenMM~8.5.2~\citep{eastman2024openmm8} \texttt{CustomIntegrator} on the CPU platform in float64. The model forces (float32) are passed in at every step through a \texttt{CustomExternalForce}. Coordinates are centred (mean position subtracted) before every model call. \emph{NVE}: 10\,ps of Langevin dynamics (friction 1\,ps$^{-1}$), removal of the centre-of-mass momentum at the hand-off, then $10^6$ leapfrog steps (1\,ns). The temperature is computed with $3N-3=123$ degrees of freedom. \emph{NVT}: $10^6$ steps (1\,ns) of leapfrog Langevin dynamics in the B-O-A splitting (friction 1\,ps$^{-1}$) without a separate equilibration. Here the thermostat also acts on the centre of mass, so the temperature uses $3N=126$ degrees of freedom. The seed 2024 sets both the initial velocities and the thermostat noise. Energies and frames are written every 2\,ps (500 frames per run). Each run used one NVIDIA L40S. Both runs completed the full $10^6$ steps without failure.

\paragraph{Model.}
\textsc{AtomTrick} is the MD22 Ac-Ala3-NHMe model of Table~\ref{tab:md22} (3,730,368 parameters), run compiled (\texttt{make\_fx} + \texttt{torch.compile}) at matmul precision \texttt{highest}.

\paragraph{Results.}
Table~\ref{tab:md_stats} summarises the runs and Fig.~\ref{fig:md_nve} shows the NVE energy and NVT temperature traces. The NVE drift is the least-squares slope of the per-atom total energy over 1\,ns. Its standard error is close to that of a block bootstrap (50\,ps blocks), because consecutive 2\,ps frames are nearly uncorrelated. The drift is consistent with zero. The mean NVE temperature (281\,K) reflects the total energy fixed at the end of the 10\,ps equilibration (291\,K at the hand-off); for 42 atoms this is one draw from the canonical energy distribution. The run neither heats nor cools over the nanosecond. In NVT, the temperature fluctuations (38.6\,K) match the canonical value $300\sqrt{2/126}=37.8$\,K, and the temperature drift is not significant (standard error $\approx$6\,K/ns). The mean temperature is 10.6\,K above the 300\,K setpoint (standard error of the mean 1.9\,K) and stable over the run (excluding the first 50\,ps changes it by less than 0.5\,K). The offset is in line with the finite-time-step bias of the kinetic temperature: the temperature is computed from the half-step velocities of the leapfrog (B-O-A) Langevin scheme, which for a harmonic mode of angular frequency $\omega$ overestimate the kinetic temperature by a factor $1/(1-(\omega\Delta t/2)^2)$, about 9--11\% for the unconstrained X--H stretches (3000--3400\,cm$^{-1}$) at $\Delta t = 1$\,fs.

Table~\ref{tab:rama} gives the Ramachandran class populations from the NVT run, with the three residues pooled (1{,}500 $(\phi,\psi)$ samples). The C7$_\text{eq}$ and C7$_\text{ax}$ basins, the $\alpha_R$ region and the bridge region hold most of the samples, and the C7 hydrogen bond is present in about four fifths of the C7 samples. All statistics come from one 1\,ns trajectory per ensemble, started from frame~0 with seed 2024, and show that the potential remains stable and samples the expected basins. The 1\,ns runs are about 12 times longer than the MD22 reference data for this molecule (85{,}109 AIMD frames at 1\,fs, $\approx$85\,ps, sampled at 500\,K).

\begin{table}[t]
  \caption{1\,ns MD of Ac-Ala3-NHMe at 300\,K ($\Delta t=1$\,fs), one trajectory per ensemble. NVE: total-energy drift (least-squares slope $\pm$ standard error), RMS fluctuation of the per-atom total energy, and mean and standard deviation of $T$ ($3N-3$ degrees of freedom). NVT (Langevin, 1\,ps$^{-1}$): mean and standard deviation of $T$ ($3N$ degrees of freedom) and $T$ drift.}
  \label{tab:md_stats}
  \centering
  \footnotesize
  \setlength{\tabcolsep}{3pt}
  \begin{tabular}{@{}lc@{}}
    \toprule
    & \textsc{AtomTrick} \\
    \midrule
    \multicolumn{2}{@{}l}{\emph{NVE (after 10\,ps Langevin equilibration)}} \\
    Drift (meV/atom/ns) & $-0.17\pm0.16$ \\
    RMS fluctuation (meV/atom) & 1.02 \\
    $\langle T\rangle\pm\sigma_T$ (K) & $281.2\pm25.9$ \\
    \midrule
    \multicolumn{2}{@{}l}{\emph{NVT (300\,K)}} \\
    $\langle T\rangle\pm\sigma_T$ (K) & $310.6\pm38.6$ \\
    $T$ drift (K/ns) & $+2.6$ \\
    \bottomrule
  \end{tabular}
\end{table}

\begin{table}[t]
  \caption{Ramachandran class populations (\%) in the 1\,ns NVT run, three residues pooled (1{,}500 samples; priority-ordered $(\phi,\psi)$ boxes), and hydrogen-bond rates within classes. Each $(\phi,\psi)$ sample takes the first box it falls in, in the order $\alpha_R$ $[-125,-30)\times[-90,-10)$, C7$_\text{eq}$ $[-125,-45)\times[40,100)$, PPII $[-100,-50)\times[105,180]$, $\beta$/C5 $[-180,-100)\times[105,180]$, bridge $[-125,-30)\times[-10,40)$, $\alpha_L$ $[25,100)\times[5,100)$, C7$_\text{ax}$ $[30,120)\times[-110,-20)$ ($\phi\times\psi$, degrees); samples in no box are unassigned.}
  \label{tab:rama}
  \centering
  \footnotesize
  \begin{tabular}{@{}lc@{}}
    \toprule
    Class & \textsc{AtomTrick} \\
    \midrule
    C7$_\text{eq}$ / inverse $\gamma$ & 23.6 \\
    $\alpha_R$ & 19.0 \\
    Bridge / $\delta_R$ & 16.1 \\
    PPII & 1.3 \\
    $\beta$ / C5 & 3.7 \\
    $\alpha_L$ & 0.1 \\
    C7$_\text{ax}$ / $\gamma$ & 24.1 \\
    Unassigned & 12.2 \\
    \midrule
    C7 H-bond in C7$_\text{eq}$ (H$\cdots$O $<2.5$\,\AA{}) & 79 \\
    C7 H-bond in C7$_\text{ax}$ (H$\cdots$O $<2.5$\,\AA{}) & 86 \\
    C5 contact in $\beta$/C5 (N-H$\cdots$O $<2.6$\,\AA{}) & 78 \\
    \bottomrule
  \end{tabular}
\end{table}

%% ---------------------------------------------------------------------------
\section{Code release}
\label{app:repro}

Code, configurations and reproduction scripts are released at \url{https://github.com/lurw2000/AtomTrick}. Every experiment is defined by a stack of YAML configuration files whose headers state what it reproduces. A driver script per benchmark (rMD17, rMD17 ablations, MD22, SPICE) trains all runs and chains the evaluation; it runs locally or on a SLURM cluster and skips finished runs. Data scripts download rMD17, MD22 and the MACE-OFF23 SPICE files, build the splits (including the force-filtered SPICE test file) and verify them against array-level checksums. An evaluation script scores a stored checkpoint on its test split and reproduces every \textsc{AtomTrick} test error in this paper, and aggregation scripts compute the seed statistics and the comparisons with the baselines. The release also contains the latency harness for \textsc{AtomTrick} and the four baselines (with the patches applied to the baseline code), the OpenMM driver and analysis scripts of App.~\ref{app:md}, and a test suite covering $\mathrm{O}(3)$ equivariance including reflections, finite-difference forces and parameter counts. Third-party code (TorchMD-Net, MACE, Equiformer, EquiformerV2, OCP and GotenNet) is listed with its notices.

\end{document}